\documentclass{article}

\usepackage{PRIMEarxiv}

\usepackage[utf8]{inputenc}
\usepackage[T1]{fontenc}
\usepackage{hyperref}
\usepackage{url}
\usepackage{booktabs}
\usepackage{amsfonts}
\usepackage{nicefrac}
\usepackage{microtype}
\usepackage{lipsum}
\usepackage{fancyhdr}
\usepackage{graphicx}
\usepackage{amsmath}
\usepackage{multirow}
\usepackage{adjustbox}
\usepackage{subcaption}
\graphicspath{{media/}}

\title{A Differentiable Polar Histogram Front End \\ for Ultra-Lightweight Medical Image Classification
}

\author{
  Shaz Nazar Karumarot\\
  Department of Computer Applications \\
  Cochin University of Science and Technology\\
  \texttt{shaz@cusat.ac.in} 
}

\begin{document}
\maketitle

\begin{abstract}
Deploying deep learning for medical image classification is often constrained by the size of the networks that lead current benchmarks, yet many diagnostic cues are mostly local edges, texture and structures that need not be learned entirely from scratch. We investigate whether encoding this structure explicitly at the early stage allows a drastically smaller network to remain competitive. We propose the Differentiable Polar Histogram (PolarHist), a trainable front-end in which five learnable 3×3 filters produce responses that are converted into angles and energies which are soft-binned into a dual-spectrum histogram over spatial cells. Combined with a compact separable-convolution body and a prototype classifier on an L2-normalized embedding, the resulting network, PolarHist-Net, requires only 13.7–15.1K parameters and 0.0158 GFLOPs. We evaluate it on 20 datasets spanning radiography, ultrasound, MRI, CT, OCT, histology, cytology, dermoscopy, fundus and microscopy imaging, training from scratch without augmentation, pretraining or imbalance handling. On nine datasets where all baselines were trained from scratch under the same setup, it reaches 93.1\% mean accuracy, 1.3 points below DenseNet-121 with roughly 500× fewer parameters, and ahead of EfficientNet-B0, ResNet-50 and MobileNetV3-Small. On MedMNIST+ (128×128), against ten pretrained models, it attains 82.3\% mean accuracy, exceeding three of them and trailing the rest by 0.9–4.1 points at 500–10,000× fewer parameters. The PolarHist provides inductive bias with very few parameters, and the prototype head supports exemplar-based inspection of predictions. These results indicate that a differentiable histogram front-end can be an effective route to accurate and efficient medical image classification. 
\end{abstract}


\section{Introduction}
Medical image analysis strengthens modern diagnostics, supporting the non-invasive detection, classification and tracking of pathology across many modalities. Deep learning, led by convolutional networks and, more recently, vision transformers, has become the method of choice across these tasks \cite{litjens_survey_2017}, and standardized collections such as MedMNIST \cite{yang_medmnist_2023} now allow architectures to be compared across modalities, dataset scales and tasks. However, the prevailing trend has been towards larger and increasingly pretrained models, whose costs sit uneasily with clinical reality \cite{linguraru2024clinical}. Medical datasets are typically small compared with natural-image datasets, and data scarcity is a recognized obstacle in this field \cite{litjens_survey_2017}, which makes heavily parameterized models prone to overfitting. Their computational demands and opaque decision-making further limit deployment and clinical trust, particularly in resource-constrained clinical environments. Yet evidence that scale is strictly necessary remains mixed. A systematic benchmark on MedMNIST+ found that higher input resolutions do not consistently improve performance beyond a certain point, and that computationally efficient training schemes are viable alternatives to costly end-to-end training \cite{doerrich_rethinking_2025}. Similarly, on two large-scale medical imaging tasks, small convolutional networks performed comparably to standard ImageNet architectures \cite{raghu_transfusion_2019}. How much capacity a medical classifier actually needs therefore remains underexplored.

One reason to suspect that much of this capacity is spent redundantly lies in what medical images look like. Unlike natural images, they are often defined less by object-level variation than by subtle differences in tissue texture, cellular density and local structure, which mostly appear as boundaries, ridge and tube-like patterns and texture \cite{depeursinge2014three, raghu_transfusion_2019}. Such low-level structure is well understood analytically. Classical image analysis has long relied on hand-crafted descriptors that capture local gradients, edge orientations, or texture patterns to characterize image structure\cite{ojala_multiresolution_2002, lowe_distinctive_2004, dalal_histograms_2005} and in medical imaging, second-order (Hessian) analysis serves as a tool for capturing blob-like, tubular or plate-like structures \cite{sato_three-dimensional_1998, wells_multiscale_1998}. However, classical descriptors are non-differentiable and static. They cannot adapt to a target domain or be optimized jointly with a classifier. And as learned features came to dominate, the field largely moved away from explicit priors and employed networks to rediscover this structure from data \cite{battaglia2018relational}. When data and parameter budgets are constrained, relying on scale is an inefficient way to recover existing domain knowledge. 

Several lines of work have tried to bring classical priors into deep networks \cite{bruna_invariant_2013, juefei-xu_local_2017, luan_gabor_2018, peeples_histogram_2026, telceken_new_2026, ahmed_lightweight_2026, al-wajih_phog-net_2026}. 
These works establish that structured priors and small budgets are viable. But they also have limitations. 
Many pipelines compute a descriptor once outside the network, and concatenate it with learned features where the descriptor is fixed, non-differentiable, and therefore non-adaptable. Others place predefined filter banks inside the network, such as scattering transforms or Gabor front ends which are compact, but they can require dataset-specific configuration and inject structure only through linear filtering. Learnable variants, including Gabor CNNs and learnable histogram layers, adapt filters or bins, but have largely been studied with larger backbones, shallow classifiers or non-medical data and do not necessarily incorporate differential structural information. Also, compact medical networks reduce cost mainly through architectural design rather than explicit priors, and can still operate at high parameters or FLOPs.
However, to the best of our knowledge, no existing method pairs trainable filters with a differentiable, energy-weighted, dual-spectrum angular cell histogram in a single front end that supports a network of this size.

To address these limitations, we propose PolarHist, a front end that introduces structure into the network through its computation (Fig.~\ref{hpsdcnn}). It applies five trainable $3\times3$ filters, converts their responses into magnitudes and angles, and accumulates energy-weighted soft histograms over spatial cells, inspired by the design of classical cell-based descriptors \cite{dalal_histograms_2005} but fully differentiable. The filters are initialized from Sobel and finite-difference Hessian operators as a starting point and trained jointly with the rest of the network. In our experiments a single PolarHist configuration is used on every dataset, without dataset-specific tuning, to compare performance under consistent conditions. Our hypothesis is that providing this structure explicitly frees the remaining layers to concentrate on higher-level abstraction, so that a far smaller body suffices. A $2\times2$ convolution mixes adjacent cells, and a compact separable-convolution body followed by a prototype-based classifier on an L2-normalized embedding \cite{wang_normface_2017, snell_prototypical_2017, yang_robust_2018} completes the model.  

The prototype head is also chosen for a second reason. In high-stakes domains, it has been argued that designing inherently interpretable models is preferable to explaining black boxes after the fact \cite{rudin_stop_2019}. Prototype-based reasoning, in which a network compares an image with learned prototypical parts and combines the evidence for classification \cite{chen_this_2019}, is a realization of this idea. We take a minimal approach and our prototypes are class-level vectors in the embedding space rather than image parts, and a learnable temperature sets the sharpness of the resulting logits. We therefore make a modest claim that predictions can be related to the training exemplars nearest to the predicted prototype, which supports case-based inspection but does not localize evidence within an image.

We evaluate the model on 20 datasets covering radiography, ultrasound, MRI, CT, OCT, histology, cytology, dermoscopy, fundus and microscopy imaging. It is trained without augmentation, pretraining or imbalance handling to isolate the contribution of the architecture. On 11 MedMNIST+ datasets at $128\times128$, we compare against ten pretrained convolutional and transformer baselines, and on nine other datasets against four models trained from scratch under the same experimental setup. As Fig.~\ref{acc_flops} shows, the model stays far to the left of all baselines in computational cost while remaining competitive in performance with much larger baselines. Ablations indicate that PolarHist outperforms a standard convolutional front end, and that even with the separable convolutional body removed (about 2.4K parameters) the model retains most of its accuracy on some datasets. Performance is lower on color-dependent and very fine-grained tasks, which we interpret as a limitation of the model’s grayscale, geometry-driven design.

The main contributions of this work are:

\begin{itemize}
    \item We introduce PolarHist, a trainable front end that converts filter responses into magnitudes and angles, and accumulates them as energy-weighted, soft-binned dual-spectrum histograms over spatial cells, resulting in a differentiable form of cell-histogram descriptors that can be optimized end to end and with minimal cost.

    \item We present an ultra-lightweight classification network combining PolarHist with a separable-convolution body and a prototype head on a hyperspherical embedding that requires only about 14K parameters and 0.0158 GFLOPs per $128\times128$ image, roughly two to three orders of magnitude cheaper than most standard baselines.

    \item We evaluate on 20 datasets across diverse modalities, and compare against standard baselines, and present ablation studies and qualitative analyses including examining PolarHist channels, prototype purity, nearest-exemplar retrieval and inspecting failure cases.
\end{itemize}

The remainder of this paper is organized as follows. Section~\ref{sec2} reviews related work, Section~\ref{sec3} presents the proposed method, Section~\ref{sec4} describes the experiments and results, Section~\ref{sec5} presents the discussion, and Section~\ref{sec6} concludes the paper.

\section{Related Work}
\label{sec2}
\subsection{Compact architectures for medical image classification}

Standardized datasets have made architectures comparable across modalities and dataset sizes. MedMNIST v2 provides 12 two-dimensional and 6 three-dimensional standardized biomedical datasets \cite{yang_medmnist_2021, yang_medmnist_2023} and the MedMNIST+ benchmark evaluates pretrained convolutional and transformer models on them \cite{doerrich_rethinking_2025}. Its findings suggest that higher input resolution and model scale do not consistently improve performance beyond a certain point, and that computationally efficient training schemes and foundation models are viable alternatives to costly end-to-end training. Yet architectural progress has mostly moved toward larger and more heavily pretrained models. Notable examples include MedViT, whose variants span 10.8M to 45.8M parameters \cite{manzari_medvit_2023}, and MedMamba, whose architectures scale from 15.2M to 48.1M parameters with 2.0 to 7.4 GFLOPs \cite{yue_medmamba_2024}. Even general-purpose efficient networks such as MobileNetV3 and EfficientNet \cite{howard2019searching, tan2019efficientnet} fine-tuned for these tasks remain at roughly a million parameters or more even in their smallest variants.

Medical-specific compact designs have been proposed by reducing cost by changing the token mixer, the activation or the connectivity. LiteFusionNet fuses features by concatenation and reports results across several imaging modalities \cite{asif_litefusionnet_2024}. KAN-based transformers replace fixed activations with learnable univariate spline functions \cite{liu2025kan}. MedVK uses decoupled KAN-based spatial and channel modeling and reaches about $3.0-21.3$M parameters and $0.07-0.19$ GFLOPs \cite{pan_medvk_2026}, and MedKAFormer substitutes KAN layers for transformer MLPs at 12.47M parameters and 5.99 GFLOPs \cite{wang_medkaformer_2025}. However, because spline evaluation is memory-intensive, it creates GPU memory bottlenecks and limits scalability on high-resolution medical images \cite{yang2025kolmogorov}. State-space models include ALMamba with 8.60M parameters and 1.93 GFLOPs \cite{jinaga_adaptive_2025}. However, scanning a 2-D grid as a 1-D sequence could discard some of the grid's native neighborhood structure \cite{xiao2025spatial}. Structural re-parameterization, as in ERoHPRF with 2.51M parameters \cite{wu_expert-like_2026}, fuses heterogeneous multi-branch receptive fields into a single convolutional kernel for inference, eliminating the need for multi-branch execution, but the operator is still a static dense kernel. More aggressive compression has also been explored. CNN-O-ELMNet combines a convolutional feature extractor with an extreme learning machine optimized by an imperialist competitive algorithm, and reports 2,481 trainable parameters on lung-disease classification tasks \cite{agarwal_cnn-o-elmnet_2024}. ExLNet combines depthwise convolutions with squeeze-and-expand blocks in a 0.14M-parameter network for chest radiograph diagnosis \cite{kumar_extremely_2023}. For lung ultrasound, Mini-COVIDNet adapts MobileNet and trains it with focal loss to detect COVID-19 \cite{awasthi_mini-covidnet_2021}. However, these models are designed and evaluated for specific modalities. ML-ConvNet uses re-parameterized convolutions and attention, and has about 4.2K parameters, but it operates at 512×512 with 924M FLOPs and uses oversampling and augmentation \cite{ayivi_compact_2026}. 

\subsection{Handcrafted descriptors and structured priors in deep networks}

Handcrafted descriptors served as an early recipe for robust recognition. Gradient-orientation histograms with local contrast normalization outperformed existing feature sets for human detection \cite{dalal_histograms_2005}. In medical imaging, Hessian eigenvalue analysis became the standard tool for tubular structures. Sato et al. built a line filter from the eigenvalues of the 3-D Hessian \cite{sato_three-dimensional_1998} and Frangi et al. derived a vesselness measure from all of them \cite{wells_multiscale_1998}. The two families capture different aspects of local structure. At the center line of a thin ridge, the gradient vanishes and flips sign across it, so a first-order orientation histogram sees two opposed edges and not one line, while second-order responses peak there. First and second-order kernels are therefore potentially complementary starting points for a filter bank. 

The most common hybrid computes a descriptor once outside the network, and concatenates it with learned features. FeatFusion-ViT appends static HOG vectors to Vision Transformer patch tokens before the classification head \cite{telceken_new_2026}. Here, a linear layer must integrate a low-dimensional gradient histogram with high-dimensional attention tokens, and no gradient reaches the descriptor. Tan et al. introduced 3D-GLCM CNN, which uses volumetric gray-level co-occurrence matrices as inputs to a CNN for colorectal polyp classification \cite{tan_3d-glcm_2020}. Zhang et al. proposed MM-GLCM-CNN, using multi-scale and multi-level GLCM representations with an adaptive multi-input CNN and an adaptive weight network to extract texture characteristics \cite{zhang_mm-glcm-cnn_2023}. Sharafi et al. combined LBP, GLCM, and HOG descriptors with deep features across multiple mammographic image representations, using PCA and fuzzy k-NN for classification \cite{sharafi_two-level_2026}. Other studies have also explored the use of handcrafted texture descriptors in medical image classification alongside deep learning or conventional classifiers \cite{zhang_investigation_2019, karumarot_efficient_2026}.

Another method involves embedding the descriptor inside the network, but keeping its parameters fixed. PHOG-Net places pyramid-HOG descriptors beside a ResNet-18 stem using fixed 3×3 Sobel operators and a fixed number of orientation bins \cite{al-wajih_phog-net_2026}. Because hard binning is not differentiable and the Sobel filters are fixed, it cannot adapt with the loss. A Gabor hybrid model places a pre-designed Gabor filter-bank frontend with low and high-pass channels before a compact SE-CNN resulting in 0.34M parameters and 0.60 GFLOPs \cite{ahmed_lightweight_2026}. It reports that the best filter-bank configuration differed across the five datasets and had to be tuned for each, and they list automated filter optimization as future work. Local binary CNNs use fixed sparse binary filters combined by learnable linear weights, inspired by local binary patterns \cite{juefei-xu_local_2017}. Wavelet scattering networks cascade wavelet convolutions with modulus and averaging operators, and their first layer resembles SIFT-type descriptors \cite{bruna_invariant_2013}. Oyallon et al. showed that early CNN layers can be replaced by a scattering network, and that such geometric priors help in the small-sample regime \cite{oyallon_scattering_2019}. 

Structured receptive field networks learn linear combinations of a Gaussian-derivative basis up to third order and perform well on small datasets, including brain MRI \cite{jacobsen_structured_2016}. However, the output is still a linear filter bank. Steerable-filter CNNs target rotation equivariance rather than descriptor construction \cite{weiler_learning_2018}. Gabor CNNs modulate learnable kernels with Gabor filters to reduce parameters and strengthen robustness to orientation and scale \cite{luan_gabor_2018}, and deformable Gabor convolutions extend this to biomedical classification \cite{gong_deformable_2021}. On the histogram side, the learnable histogram layer learns bin centers and widths jointly with the network \cite{leibe_learnable_2016}, but it bins intermediate feature values rather than explicitly encoding structured gradient-orientation information. The piecewise differentiability of the HOG computation has also been explored for pre-image reconstruction and pose estimation \cite{chiu_kernel_2015}. Peeples et al. \cite{peeples_histogram_2026} introduced NEHD, which makes the edge kernels and the histogram's bin centers and widths learnable, and showed that a learned edge histogram outperforms its handcrafted counterpart. The evaluation, however, was limited to a single feature layer followed by a linear classifier, with integration into deeper networks and better multichannel handling left as future work, and BloodMNIST was its only medical benchmark on which it reported 83.60\% accuracy. In contrast to these approaches, PolarHist places the structure in the nonlinear computation that follows them including magnitudes, angles and energy-weighted soft histograms over cells. 

\subsection{Prototype-based and interpretable classification}

Post-hoc explanation methods such as Grad-CAM indicate where a network looked \cite{selvaraju_grad-cam_2017}, but not exactly why it decided as it did, and explanations generated after training are not guaranteed to be faithful to the underlying computation. This is a central argument for designing high-stakes models to be interpretable from the start \cite{rudin_stop_2019}. Prototype classifiers are one such design. They classify by distance to class representatives in a learned metric space \cite{snell_prototypical_2017} and have been proposed as more robust alternatives to the softmax layer \cite{yang_robust_2018}. Related metric-learning approaches also use hypersphere-normalized feature embeddings and class-specific representative vectors \cite{wang_normface_2017}, and autoencoder-based prototype architectures enable case-based reasoning through learned latent representations \cite{li_deep_2018}. Prototypical part networks and trees go further by classifying from learned image parts and prototype-driven decision paths \cite{chen_this_2019, nauta_neural_2021}. In medical imaging, this idea has been applied to case-based reasoning for mammography \cite{barnett_case-based_2021} and to chest radiography with both global and local explanations \cite{kim_xprotonet_2021}. Concept bottleneck models take a different path, explaining predictions through human-specified concepts, but they require concept annotations at training time \cite{koh_concept_2020}.

A practical difficulty is computational cost. Part-prototype networks compare each prototype with every spatial position of a deep feature map, and are usually trained in stages that include projecting the prototypes onto training patches \cite{chen_this_2019}. Recent medical variants build on heavy backbones. ProtoIENet pairs prototype reasoning with a multi-stage transformer encoder at 24.6M parameters and 7.9 GFLOPs \cite{wang_protoienet_2026}. ExPIC uses a cluster-oriented training strategy that alternates between feature extractor fine-tuning and prototype identification, using a clustering loss to improve prototype representativeness \cite{vasconcellos_explainable_2025}. Other recent interpretable methods rely on post-hoc saliency or uncertainty estimation over large residual backbones. BASIC combines residual feature extraction with Bayesian uncertainty estimation and Grad-CAM visualizations \cite{sagar_basic_2026}, whereas Ullah et al. integrate statistical feature representations with visual and rule-based explanations \cite{ullah_novel_2025}. Finally, temperature is commonly used as a calibration parameter fitted after training \cite{guo_calibration_2017}, but here it is simply learned jointly with the network as a logit scale. Our prototypes are simple class-level vectors rather than image parts, and no concept or part annotations are needed.

\section{Methodology}
\label{sec3}
This section describes the proposed method. We first provide an overview of the network in Section \ref{sec3.1}. Section \ref{sec3.2} introduces PolarHist, which converts the responses of a small trainable filter bank into magnitudes, angles and energy-weighted histograms. Section \ref{sec3.3} describes the convolutional body which uses separable convolutions to be as compact as possible, and Section \ref{sec3.4} describes the prototype-based classifier head.

\subsection{Overall Architecture}
\label{sec3.1}
The proposed network is designed to investigate whether explicit structural encoding can reduce the representational burden placed on conventional convolutional feature extractors while maintaining competitive classification performance under a lower parameter budget.

\begin{figure*}[h]
	\centering 
	\includegraphics[width=\textwidth]{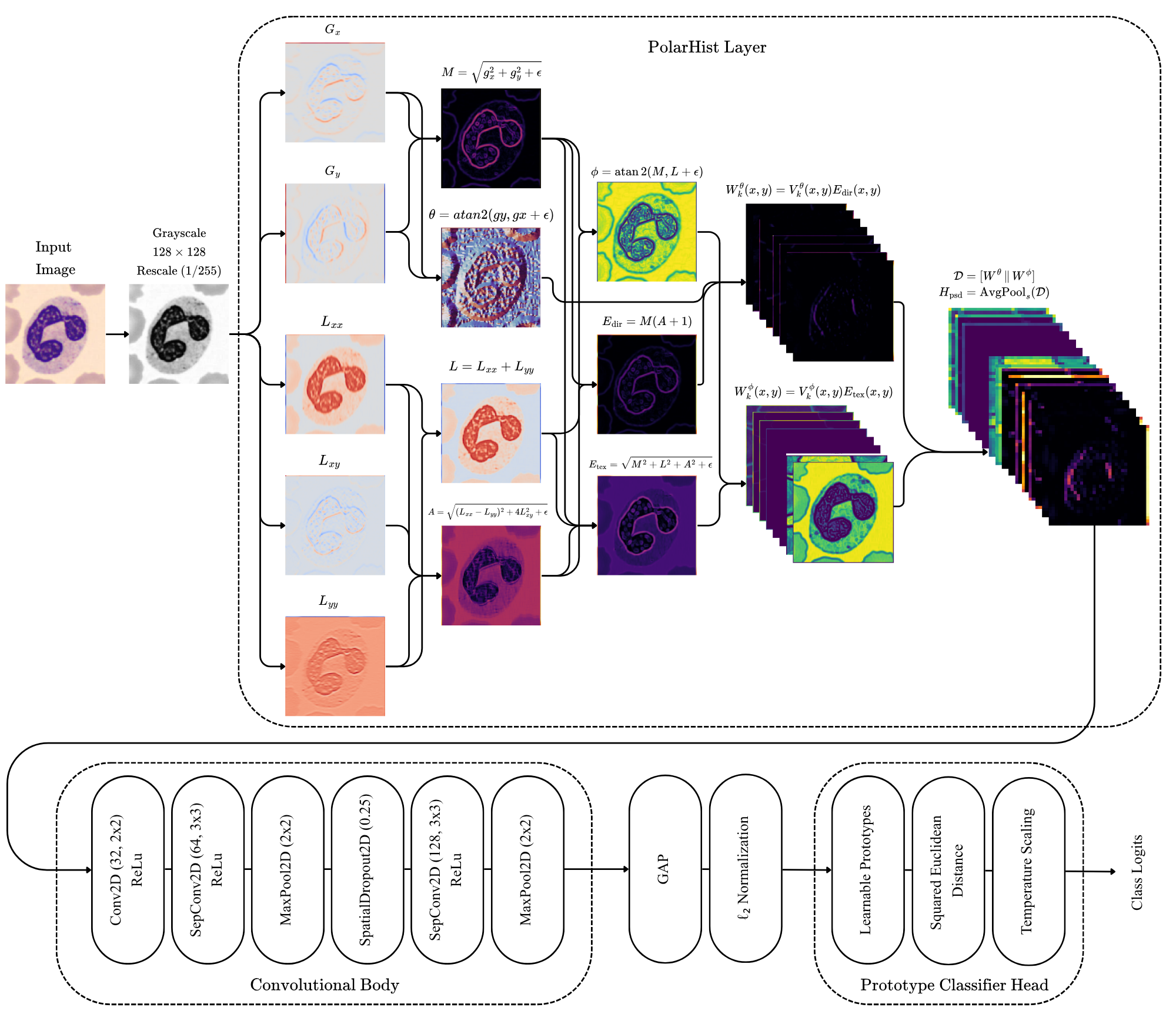}	
	\caption{The overall architecture of the proposed method.}
    \label{hpsdcnn}
\end{figure*}

Given an input image, it is converted to grayscale, resized to $128 \times 128$, and rescaled to $[0,1]$, giving $X \in \mathbb{R}^{128 \times 128 \times 1}$. The PolarHist module applies five trainable $3\times3$ filters and converts their responses into magnitude and angle maps, from which it builds a dense dual-spectrum tensor of energy-weighted angular responses, which is then average-pooled into spatial cells. A $2 \times 2$ convolution then mixes adjacent cells, inspired by the block grouping of cells in classical descriptors. The resulting features are processed by separable convolutions, globally average-pooled, and $L_2$-normalized. Finally, a prototype-based classifier computes logits as negative squared Euclidean distances between the normalized embedding and learnable class prototypes, divided by a learnable scalar temperature. An overview is given in Fig. \ref{hpsdcnn}. Table~\ref{tab:arch} summarizes the detailed configuration. The PolarHist module accounts for only 45 parameters but about 3.12 MFLOPs, while the convolutional body accounts for 13,376 parameters and 12.58 MFLOPs. For $C$ classes, the prototype classifier head accounts for $128C+1$ parameters and $6.7K+516C$ FLOPs. Overall, the network has $13,422+128C$ trainable parameters ($13,678-15,086$ for $C\in[2,13]$) and requires approximately $15.74\text{M}+516C$ FLOPs per $128\times128$ image (i.e.\ $0.0157-0.0158$ GFLOPs across all datasets considered, since only the prototype layer depends on $C$ and contributes less than $0.05\%$ of the total for $C<14$). 

\begin{table*}[h]
\centering
\caption{Detailed architecture overview of the proposed PolarHist-Net for $128\times128\times1$ inputs and $C$ classes.
}
\label{tab:arch}
\resizebox{\textwidth}{!}{%
\begin{tabular}{llcrr}
\toprule
Block & Operation & Output shape & Params & FLOPs \\
\midrule
Input  & Grayscale, Rescale to $[0,1]$ & $128\times128\times1$ & 0 & 0.03M \\
\midrule
PolarHist & 5 filters $3\times3$ & $128\times128\times5$ & 45 & 1.47M \\
       & Magnitude, angle and energy maps $(M,\theta,L,A,\phi,E_{dir},E_{tex})$ & $128\times128\times7$ & 0 & 0.34M \\
       & Energy-weighted Soft Binning ($8+8$) & $128\times128\times16$ & 0 & 1.05M \\
       & AvgPool $4\times4$ (Cells) & $32\times32\times16$ & 0 & 0.26M \\
\midrule
Body   & Conv $2\times2$, 32, ReLU & $31\times31\times32$ & 2{,}080 & 3.97M \\
       & SepConv $3\times3$, 64, ReLU & $31\times31\times64$ & 2{,}400 & 4.55M \\
       & MaxPool $2\times2$ + SpatialDropout (0.25) & $15\times15\times64$ & 0 & 0.06M \\
       & SepConv $3\times3$, 128, ReLU & $15\times15\times128$ & 8{,}896 & 3.97M \\
       & MaxPool $2\times2$ & $7\times7\times128$ & 0 & 0.03M \\
\midrule
Head   & GAP + $L_2$ normalization & 128 & 0 & 6.7K \\
       & Prototype layer & $C$ & $128C{+}1$ & $516C$ \\
\midrule
\multicolumn{3}{l}{Total ($C$)} & $13,422+128C$ & $15.74\text{M}+516C$ \\
\multicolumn{3}{l}{Total ($C=1000$)} & 141,422 & 16.26M \\
\bottomrule
\end{tabular}
}
\end{table*}

\subsection{Differentiable Polar Histogram (PolarHist)}
\label{sec3.2}
Many medical imaging modalities are often dominated by structures characterized by edges, ridge and tube-like patterns and local texture density. Such structure is largely local, and can be summarized by how strongly the image responds to a small set of filters and in which direction. PolarHist is built around this idea. It applies five trainable filters, converts their responses into magnitudes and angles, weights these by their energy, and accumulates them into a differentiable histogram over spatial cells.

\subsubsection{Filter Responses}
This module has five trainable $3\times3$ filters, which we initialize with two first-order ($w_x$, $w_y$) and three second-order ($w_{xx}$, $w_{yy}$, $w_{xy}$) kernels as a starting point:

\begin{equation}
\begin{aligned}
w_x &= [1, 2, 1]^\top [-1, 0, 1], \quad & w_y &= [-1, 0, 1]^\top [1, 2, 1] \\
w_{xx} &= \frac{1}{4}[1, 2, 1]^\top [1, -2, 1], \quad & w_{yy} &= \frac{1}{4}[1, -2, 1]^\top [1, 2, 1], \quad & w_{xy} &= \frac{1}{4}[1, 0, -1]^\top [1, 0, -1]
\end{aligned}
\end{equation}

The first-order kernels are the Sobel operators. The filters $w_{xx}$ and $w_{yy}$ are second derivatives smoothed along the orthogonal axis, and $w_{xy}$ is a mixed central difference. These filters are trained jointly with the network, and random initialization can also be used. Given a single-channel input feature map $X \in \mathbb{R}^{H \times W \times 1}$, the responses are computed by zero-padded 2D cross-correlation ($\star$):

\begin{equation}
g_x = X \star w_x,\quad g_y = X \star w_y,\quad L_{xx} = X \star w_{xx},\quad L_{yy} = X \star w_{yy},\quad L_{xy} = X \star w_{xy}
\end{equation}

For convenience, we label the responses $g_x$, $g_y$, $L_{xx}$, $L_{yy}$ and $L_{xy}$ after the kernels they start from. After training they are learned filter outputs.

\subsubsection{Magnitude and Angle Maps}
From the responses, the module derives magnitude and angle maps. A small constant $\epsilon = 10^{-6}$ is used as a numerical stabilizer, to avoid undefined gradients of the square root and $\operatorname{atan2}$ at the origin. The magnitude $M$ and angle $\theta$ of the response pair $(g_x, g_y)$ are:

\begin{equation}
M = \sqrt{g_x^2 + g_y^2 + \epsilon}, \qquad \theta = \operatorname{atan2}(g_y, \, g_x + \epsilon)
\end{equation}

The angle $\theta \in (-\pi,\pi]$ is the signed direction of this pair. At initialization it is the signed gradient direction, so it distinguishes opposite local contrast transitions that can be informative in many modalities.

Treating the remaining responses $(L_{xx}, L_{xy}, L_{yy})$ as the entries of a symmetric $2\times2$ response matrix with eigenvalues $\lambda_1$ and $\lambda_2$, we define the sum response $L$ and the anisotropy measure $A$ as:

\begin{equation}
L = L_{xx} + L_{yy} = \lambda_1 + \lambda_2, \qquad A = \sqrt{(L_{xx} - L_{yy})^2 + 4L_{xy}^2 + \epsilon} \approx |\lambda_1 - \lambda_2|
\end{equation}

$L$ is the trace of this matrix and $A$ measures how unequal the two eigenvalues are. At initialization, $L$ reflects local second-order intensity variation, and $A$ is large for ridge, line and saddle-like structures and small for isotropic, blob-like ones. These interpretations hold for the initialized filters but may become approximate as the filters adapt during training, while the computation itself is unchanged.

Finally, we define a second angle $\phi$ that relates the magnitude $M$ to the sum response $L$. At initialization, $\phi$ encodes the balance between the first-order and second-order responses:

\begin{equation}
\phi = \operatorname{atan2}(M, \, L + \epsilon)
\end{equation}

\subsubsection{Energy-Weighted Soft Binning}
To generate the learned histogram, the angular responses ($\theta$ and $\phi$) are mapped into a dual-spectrum representation. Rather than treating all pixels equally, the contribution of each pixel is weighted by its energy. The directional energy $E_{dir}$ emphasizes pixels with large magnitude $M$ and high anisotropy $A$, whereas the texture energy $E_{tex}$ captures the total energy of the responses:

\begin{equation}
E_{dir} = M\,(A + 1), \qquad E_{tex} = \sqrt{M^2 + L^2 + A^2 + \epsilon}.
\end{equation}

The additive constant in $E_{dir}$ ensures that $E_{dir}$ reduces to $M$ where $A$ vanishes, so that the votes are not suppressed in isotropic regions.

The continuous angles $\theta$ and $\phi$ are discretized into $N_{\theta} = N_{\phi} = 8$ bins, uniformly spanning the range $[-\pi,\pi]$. To keep the histogram differentiable and avoid the quantization error of hard voting, we use a soft-binning kernel. For $\alpha\in\{\theta,\phi\}$ and uniformly spaced bin centers $c_k = -\pi + \frac{2\pi (k-1)}{N}$ where $k = 1,\ldots,N$, the soft vote of pixel $(x,y)$ for the $k$-th bin is given as the clipped, sharpened cosine:

\begin{equation}
V^{\alpha}_k(x,y) = \big(\max\{0,\ \cos(\alpha(x,y) - c_k)\}\big)^4
\end{equation}

The soft votes are modulated by their corresponding energy maps to obtain the weighted responses:
\begin{equation}
W^{\theta}_k = V^{\theta}_k\,E_{dir}, \qquad W^{\phi}_k = V^{\phi}_k\,E_{tex},
\end{equation}

Because \(M>0\), the second angle satisfies \(\phi\in(0,\pi)\). Nevertheless, for consistency we retain the same symmetric bin layout for both spectra. The \(2\pi\)-periodicity of the cosine kernel ensures that the binning remains valid over this restricted range, with only the bin centered at \(-\pi/2\) remaining inactive.

Finally, the energy-weighted $\theta$ and $\phi$ responses are concatenated along the channel dimension to form a dual-spectrum tensor:
\begin{equation}
\mathcal{D} = [W^{\theta} \Vert W^{\phi}] \in \mathbb{R}^{H\times W\times (\mathbf{N_\theta + N_\phi})}
\end{equation}
where $\Vert$ denotes channel-wise concatenation.

\subsubsection{Spatial Cell Aggregation}
To reduce pixel-level noise and improve robustness to small spatial shifts, the dense spectrum is aggregated using average pooling with a kernel size and stride equal to the cell size = $4$:
\begin{equation}
\mathcal{D}_{\mathrm{out}} = \operatorname{AvgPool}_{4\times 4}(\mathcal{D})
\end{equation}
This divides the image into a grid of non-overlapping cells. Thus, each cell holds an energy-weighted soft histogram of the angles $\theta$ and $\phi$. The output of the PolarHist module has shape $H/4 \times W/4 \times 16$ (i.e., $32\times32\times16$ for $128\times128$ inputs).

\subsection{Convolutional Layers}
\label{sec3.3}
Following cell aggregation, a $2\times2$ convolution with 32 filters and ReLU activation mixes each cell with its neighbors, so that the structure spanning adjacent cells is represented jointly. 

\begin{equation}
\mathbf{X_0} = \operatorname{ReLU}\left(
\operatorname{Conv}_{2\times 2}^{32}
\left(\mathcal{D}_{\mathrm{out}}\right)
\right)    
\end{equation}

The resulting maps are processed by a compact body of depthwise-separable convolutions, which factorize spatial filtering (depthwise) from channel mixing (pointwise) to reduce parameters. The body has two stages with 64 and 128 filters, respectively. Each stage uses a $3\times3$ convolution with ReLU activation followed by $2\times2$ max pooling. Spatial dropout with a rate of 0.25 is applied after the first stage to reduce feature co-adaptation. This design progressively extracts higher-level features while limiting the number of trainable parameters.

The two stages can be briefly formalized as
\begin{equation}
\begin{aligned}
\mathbf{X}_1 &=
\operatorname{MaxPool}_{2\times2}
\left(
\operatorname{ReLU}
\left(
\operatorname{SepConv}_{3\times3}^{64}(\mathbf{X}_0)
\right)
\right)
\end{aligned}
\end{equation}
\begin{equation}
\begin{aligned}
\widetilde{\mathbf{X}}_1
&=\operatorname{SpatialDropout}_{0.25}(\mathbf{X}_1)
\end{aligned}
\end{equation}
\begin{equation}
\begin{aligned}
\mathbf{X}_2 &=
\operatorname{MaxPool}_{2\times2}
\left(
\operatorname{ReLU}
\left(
\operatorname{SepConv}_{3\times3}^{128}(\widetilde{\mathbf{X}}_1)
\right)
\right),
\end{aligned}
\end{equation}

where \(\mathbf{X}_1\) denotes the output of the first stage and \(\mathbf{X}_2\) the final feature representation.

\subsection{Prototype Classification}
\label{sec3.4}
The final feature maps $\mathbf{X}_2$ are aggregated by global average pooling into an embedding $x_i\in\mathbb{R}^{D}$ ($D=128$) for each image, which is then $L_2$-normalized:

\begin{equation}
x'_i = \frac{x_i}{\lVert x_i\rVert_2}.
\end{equation}

This constrains every embedding to the unit hypersphere, providing a consistent scale for distance-based classification~\cite{wang_normface_2017}.

Instead of a dense softmax layer, we use a prototype-based classifier \cite{snell_prototypical_2017, yang_robust_2018}, which represents each of the $C$ classes by one learnable prototype vector $p_c\in\mathbb{R}^{D}$. The prototypes are collected in a trainable matrix $P\in\mathbb{R}^{C\times D}$ initialized with glorot uniform initialization. The squared Euclidean distance from $x'_i$ to $p_c$ is

\begin{equation}
d(x'_i,c)=\lVert x'_i-p_c\rVert_2^2=\lVert x'_i\rVert_2^2+\lVert p_c\rVert_2^2-2\,x_i'^{\top}p_c .
\end{equation}

The class logits are the negative distances divided by a learnable scalar
temperature $\tau$, initialized to $1$:

\begin{equation}
z_{i,c}=-\frac{d(x'_i,c)}{\tau}.
\end{equation}

The negative sign ensures that prototypes closer to $x'$ receive higher logits. The temperature acts as a learned logit scale, so that the sharpness of the logits is set by training. The model is optimized end-to-end using the sparse categorical cross-entropy loss computed directly over these scaled logits which pulls each embedding toward its class prototype relative to the others:

\begin{equation}
\mathcal{L}=-\frac{1}{B}\sum_{i=1}^{B}
\log\frac{\exp(z_{i,y_i})}{\sum_{c=1}^{C}\exp(z_{i,c})},
\end{equation}

where $B$ is the batch size and $y_i$ is the label of sample $i$.

\section{Experiments and results}
\label{sec4}
\subsection{Datasets}
We evaluate the proposed method on 20 publicly available 2D medical image classification datasets, summarized in Table~\ref{tab:datasets}. The collection covers various modalities and clinical tasks, and varies widely in dataset size and number of classes. This allows us to assess the method across diverse clinical tasks and data settings. The official splits were used where available and a 70:10:20 (train/validation/test) splitting is used otherwise.

\begin{table*}[h]
\centering
\caption{Summary of the 20 datasets used in this work.}
\label{tab:datasets}
\small
\begin{tabular}{llcrr}
\toprule
Dataset & Modality & Task(Classes) & Dataset Size & Training / Validation / Test \\
\midrule
BloodMNIST \cite{acevedo2020dataset} & Blood microscopy & 8 & 17,092 & 11,959 / 1,712 / 3,421 \\
BreastMNIST \cite{al2020dataset} & Breast ultrasound & 2 & 780 & 546 / 78 / 156 \\
DermaMNIST \cite{tschandl2018ham10000, codella2019skin} & Dermoscopy & 7 & 10,015 & 7,007 / 1,003 / 2,005 \\
OCTMNIST \cite{kermany2018identifying} & OCT & 4 & 109,309 & 97,477 / 10,832 / 1,000 \\
OrganAMNIST \cite{bilic2023liver, xu2019efficient} & Abdominal CT (axial) & 11 & 58,830 & 34,561 / 6,491 / 17,778 \\
OrganCMNIST \cite{bilic2023liver, xu2019efficient} & Abdominal CT (coronal) & 11 & 23,583 & 12,975 / 2,392 / 8,216 \\
OrganSMNIST \cite{bilic2023liver, xu2019efficient} & Abdominal CT (sagittal) & 11 & 25,211 & 13,932 / 2,452 / 8,827 \\
PathMNIST \cite{kather2019predicting} & Colorectal histology & 9 & 107,180 & 89,996 / 10,004 / 7,180 \\
PneumoniaMNIST \cite{kermany2018identifying} & Chest X-ray & 2 & 5,856 & 4,708 / 524 / 624 \\
RetinaMNIST \cite{liu2022deepdrid} & Fundus photography & 5 & 1,600 & 1,080 / 120 / 400 \\
TissueMNIST \cite{woloshuk2021situ, ljosa2012annotated} & Kidney cortex microscopy & 8 & 236,386 & 165,466 / 23,640 / 47,280 \\
COVID-19 Radiography \cite{rahman_exploring_2021, chowdhury_can_2020} & Chest X-ray & 4 & 21,165 & 14,816 / 2,112 / 4,237 \\
Fetal Planes DB \cite{burgos2020evaluation} & Obstetric ultrasound & 6 & 12,400 & 6,374 / 755 / 5,271 \\
BRISC \cite{Fateh_2026} & Brain MRI & 4 & 6,000 & 4,000 / 1,000 / 1,000 \\
Kather-5K \cite{kather2016multi} & Histology & 8 & 5,000 & 3,500 / 480 / 1,020 \\
KU-Optofil-PBC \cite{yarikan2026large} & Peripheral blood cells & 13 & 31,488 & 22,036 / 3,142 / 6,310 \\
LAG \cite{li2019attention} & Fundus photography & 2 & 4,854 & 3,063 / 801 / 990 \\
PALM \cite{fang2024open} & Fundus photography & 2 & 1,200 & 400 / 400 / 400 \\
Mendeley LBC Cervical Cancer \cite{hussain2020liquid} & Cervical cytology & 4 & 962 & 674 / 96 / 192 \\
TB Chest X-ray \cite{rahman2020reliable} & Chest X-ray & 2 & 7,000 & 4,900 / 704 / 1,396 \\
\bottomrule
\end{tabular}
\end{table*}

\paragraph{MedMNIST} MedMNIST is a standardized collection of biomedical image datasets designed to facilitate benchmarking in medical image classification across diverse imaging modalities, dataset scales, and task settings. The original collection comprises 12 two-dimensional (2D) and six three-dimensional (3D) datasets, with images standardized to low-resolution representations and accompanied by corresponding classification labels \cite{yang_medmnist_2021}. MedMNIST+ extends the original benchmark by providing higher-resolution image versions \cite{yang_medmnist_2023}. In this work, we use the $128\times128$ versions of 11 selected 2D datasets, following their official data splits: BloodMNIST \cite{acevedo2020dataset}, BreastMNIST \cite{al2020dataset}, DermaMNIST \cite{tschandl2018ham10000, codella2019skin}, OCTMNIST \cite{kermany2018identifying}, OrganAMNIST, OrganCMNIST, OrganSMNIST \cite{bilic2023liver, xu2019efficient}, PathMNIST \cite{kather2019predicting}, PneumoniaMNIST\cite{kermany2018identifying}, RetinaMNIST \cite{liu2022deepdrid}, and TissueMNIST\cite{woloshuk2021situ, ljosa2012annotated}.

\paragraph{COVID-19 Radiography Database} The COVID-19 Radiography Database \cite{rahman_exploring_2021, chowdhury_can_2020} is a multi-institutional compilation of chest X-ray images assembled by researchers from Qatar University, the University of Dhaka, and international collaborators. It contains four classes: COVID-19, normal, viral pneumonia, and lung opacity (non-COVID lung infection). 

\paragraph{Fetal Planes DB} Fetal Planes DB \cite{burgos2020evaluation} is a collection of routinely acquired maternal-fetal screening ultrasound images from multiple clinical centers and operators. It is manually annotated by expert clinicians into six classes: four fetal anatomical planes (abdomen, brain, femur, thorax), the maternal cervix, and an other category. Data splitting was done at the patient level. 

\paragraph{BRISC} BRISC \cite{Fateh_2026} contains 6,000 expert-annotated T1-weighted brain MRI slices covering multiple anatomical planes. These are categorized into multiple classes labeled as glioma, meningioma, pituitary tumor, or no tumor.

\paragraph{Kather-5K} Kather-5K \cite{kather2016multi} is a histological benchmark of 5,000 non-overlapping RGB patches ($150\times150$ pixels) extracted from formalin-fixed paraffin-embedded primary colorectal adenocarcinomas and digitized at 20$\times$ magnification. Each patch belongs to one of 8 tissue categories:  tumor epithelium, simple stroma, complex stroma, immune cells, debris, normal mucosa, adipose tissue, and background. 

\paragraph{KU-Optofil-PBC} KU-Optofil-PBC \cite{yarikan2026large} comprises 31,488 expert-annotated peripheral blood cell images acquired using optical filtration microscopy. The dataset covers 13 cell classes, including common cell types, such as segmented neutrophils and lymphocytes, as well as less frequent subtypes, including myelocytes, blasts, and reactive lymphocytes. 

\paragraph{LAG} The Large-scale Attention-based Glaucoma (LAG) \cite{li2019attention} dataset comprises 4,854 color fundus images, including 1,711 images of suspected glaucoma and 3,143 non glaucomatous cases. Diagnostic labels were assigned by glaucoma specialists based on comprehensive clinical assessments, including intraocular pressure, visual field measurements, and optic disc examination.

\paragraph{PALM} PALM \cite{fang2024open} is a challenge dataset of 1,200 color fundus images for pathologic myopia, with binary diagnostic labels (pathologic myopia versus non-pathologic myopia). 

\paragraph{Mendeley LBC Cervical Cancer} The Mendeley LBC Cervical Cancer dataset \cite{hussain2020liquid} contains liquid-based cytology cervical screening images captured at 40$\times$ magnification from 460 patients. Following The Bethesda System, images are labeled into four classes: negative for intraepithelial lesion (NILM), low-grade (LSIL) and high-grade (HSIL) squamous intraepithelial lesions, and squamous cell carcinoma (SCC).

\paragraph{TB Chest X-ray Database} The TB Chest X-ray Database \cite{rahman2020reliable} was compiled by researchers from Qatar University, the University of Dhaka, and clinical collaborators from public repositories including the Montgomery, Shenzhen, and Belarus cohorts and the NIAID TB portal. It provides 7,000 chest X-rays labeled as normal or tuberculosis.

\subsection{Implementation Details}
All images were converted to grayscale, resized to $128\times128$, and rescaled to $[0,1]$ by a $1/255$ layer. To isolate the contribution of the proposed architectural design, we did not employ any domain-specific preprocessing, data augmentation, pre-training, or class-imbalance handling techniques like resampling or loss weighting. 

During the training process, we used the Adam~\cite{kingma_adam_2014} optimizer with a learning rate of $10^{-3}$, with sparse cross-entropy loss computed on the prototype-distance logits to optimize the model parameters. We trained the model for a maximum of 250 epochs with a batch size of 32. All models were implemented in Python using TensorFlow 2.15. The model checkpoint corresponding to the epoch with the highest validation accuracy was saved and used for final inference.

\subsection{Evaluation Metrics}
We report Accuracy (Acc), macro-averaged Precision, Sensitivity, Specificity, F1-score, and the one-vs-rest Area Under the Receiver Operating Characteristic Curve (AUC) as the evaluation metrics. Computational complexity is reported in terms of floating-point operations (FLOPs) and the number of trainable parameters.

We additionally report {prototype purity} to assess the class alignment of the learned prototypes. For each prototype $p_c$, let $\mathcal{N}_k({p}_c)$ denote the indices of its $k$ nearest samples in the L2-normalized embedding space under squared Euclidean distance. Purity@$k$ is given as the fraction of these samples that belong to class $c$, macro-averaged over all classes:
\begin{equation}
\mathrm{Purity@}k=\frac{1}{C}\sum_{c=1}^{C}\frac{1}{k}\sum_{i\in\mathcal{N}_{k}(\mathbf{p}_c)}\mathbb{1}[y_i=c].
\end{equation}

\subsection{Results}

\subsubsection{Performance on MedMNIST}
Table~\ref{tab:medmnist} compares the proposed model with ten pretrained convolutional and transformer-based baseline models on the MedMNIST datasets. The baseline results are adopted from the official benchmark study~\cite{doerrich_rethinking_2025}, using the $128 \times 128$ data and official splits. Notably, all reference baselines are end-to-end fine-tuned from pretrained weights, while our model is trained from scratch. 

\begin{table*}[h]
\centering
\caption{Performance comparison of the proposed method across 11 MedMNIST benchmarks. Evaluation metrics reported are ACC (\%) and AUC, alongside parameter counts (Params) and computational cost (FLOPs).}
\label{tab:medmnist}
\begin{adjustbox}{width=\textwidth}
\begin{tabular}{l *{6}{cc}}
\toprule
\multirow{2}{*}{\textbf{Model}} & \textbf{Params} & \textbf{FLOPs} & \multicolumn{2}{c}{\textbf{BloodMNIST}} & \multicolumn{2}{c}{\textbf{BreastMNIST}} & \multicolumn{2}{c}{\textbf{DermaMNIST}} & \multicolumn{2}{c}{\textbf{OCTMNIST}} & \multicolumn{2}{c}{\textbf{OrganAMNIST}} \\
\cmidrule(lr){2-3} \cmidrule(lr){4-5} \cmidrule(lr){6-7} \cmidrule(lr){8-9} \cmidrule(lr){10-11} \cmidrule(lr){12-13}
& (M) & (G) & ACC & AUC & ACC & AUC & ACC & AUC & ACC & AUC & ACC & AUC \\
\midrule
VGG16          & 138.36 & 10.23  & 98.52 & 0.9993 & 89.32 & 0.9240 & 81.80 & 0.9571 & 90.50 & 0.9873 & 94.24 & 0.9975 \\
AlexNet        & 61.09  & 0.48   & 97.74 & 0.9989 & 90.60 & 0.9397 & 80.42 & 0.9513 & 80.57 & 0.9792 & 95.34 & 0.9979 \\
ResNet-18      & 11.68  & 1.14   & 98.34 & 0.9992 & 85.47 & 0.8778 & 79.19 & 0.9346 & 84.03 & 0.9777 & 96.21 & 0.9984 \\
DenseNet-121   & 7.97   & 1.82   & 98.90 & 0.9992 & 85.68 & 0.8663 & 81.76 & 0.9571 & 89.83 & 0.9860 & 96.51 & 0.9988 \\
EfficientNet-B4 & 19.34  & 1.00   & 96.00 & 0.9978 & 76.50 & 0.7673 & 73.83 & 0.8932 & 80.73 & 0.9809 & 95.58 & 0.9985 \\
ViT-B/16       & 86.07  & 11.08  & 97.54 & 0.9991 & 82.48 & 0.8363 & 80.81 & 0.9589 & 87.47 & 0.9895 & 96.27 & 0.9986 \\
CLIP ViT-B/16  & 86.07  & 11.08  & 95.60 & 0.9978 & 79.06 & 0.7838 & 74.73 & 0.9251 & 83.43 & 0.9811 & 94.83 & 0.9981 \\
EVA-02 ViT-B/16 & 86.13  & 11.10  & 97.94 & 0.9992 & 72.44 & 0.7836 & 76.41 & 0.9263 & 84.33 & 0.9813 & 95.93 & 0.9984 \\
DINO ViT-B/16  & 85.30  & 11.08  & 97.54 & 0.9989 & 79.70 & 0.8358 & 79.22 & 0.9534 & 84.03 & 0.9822 & 95.96 & 0.9987 \\
SAM ViT-B/16   & 86.12  & 16.066  & 97.33 & 0.9986 & 82.91 & 0.8207 & 76.71 & 0.9066 & 87.50 & 0.9887 & 95.96 & 0.9975 \\
Ours           & $\sim$0.014     & 0.0158     & 96.84 & 0.9985 & 82.69 & 0.8490 & 72.82 & 0.8812 & 86.60 & 0.9865 & 95.19 & 0.9983 \\
\midrule
\multirow{2}{*}{\textbf{Model}} & \multicolumn{2}{c}{\textbf{OrganCMNIST}} & \multicolumn{2}{c}{\textbf{OrganSMNIST}} & \multicolumn{2}{c}{\textbf{PathMNIST}} & \multicolumn{2}{c}{\textbf{PneumoniaMNIST}} & \multicolumn{2}{c}{\textbf{RetinaMNIST}} & \multicolumn{2}{c}{\textbf{TissueMNIST}} \\
\cmidrule(lr){2-3} \cmidrule(lr){4-5} \cmidrule(lr){6-7} \cmidrule(lr){8-9} \cmidrule(lr){10-11} \cmidrule(lr){12-13}
& ACC & AUC & ACC & AUC & ACC & AUC & ACC & AUC & ACC & AUC & ACC & AUC \\
\midrule
VGG16          & 92.54 & 0.9961 & 82.36 & 0.9811 & 94.85 & 0.9942 & 87.13 & 0.9855 & 62.00 & 0.8526 & 71.62 & 0.9437 \\
AlexNet        & 93.84 & 0.9972 & 81.71 & 0.9807 & 93.00 & 0.9935 & 87.18 & 0.9785 & 58.25 & 0.8002 & 67.06 & 0.9256 \\
ResNet-18      & 93.94 & 0.9968 & 82.30 & 0.9819 & 95.27 & 0.9962 & 89.85 & 0.9791 & 59.25 & 0.8081 & 70.17 & 0.9365 \\
DenseNet-121   & 94.42 & 0.9965 & 83.18 & 0.9794 & 94.69 & 0.9970 & 89.80 & 0.9875 & 61.75 & 0.8145 & 74.25 & 0.9535 \\
EfficientNet-B4 & 90.93 & 0.9950 & 77.33 & 0.9750 & 94.20 & 0.9957 & 85.15 & 0.9691 & 53.92 & 0.7361 & 71.35 & 0.9415 \\
ViT-B/16       & 93.34 & 0.9972 & 82.94 & 0.9850 & 94.61 & 0.9967 & 83.76 & 0.9681 & 54.00 & 0.7371 & 71.29 & 0.9432 \\
CLIP ViT-B/16  & 91.54 & 0.9953 & 79.65 & 0.9796 & 92.71 & 0.9949 & 84.62 & 0.9461 & 50.58 & 0.7143 & 66.47 & 0.9232 \\
EVA-02 ViT-B/16 & 93.93 & 0.9961 & 81.19 & 0.9802 & 94.88 & 0.9969 & 83.17 & 0.9381 & 47.67 & 0.6991 & 70.42 & 0.9392 \\
DINO ViT-B/16  & 93.78 & 0.9975 & 82.72 & 0.9833 & 94.24 & 0.9968 & 90.06 & 0.9796 & 50.33 & 0.7196 & 69.35 & 0.9348 \\
SAM ViT-B/16   & 92.12 & 0.9933 & 80.61 & 0.9748 & 95.67 & 0.9966 & 86.16 & 0.9588 & 51.17 & 0.7190 & 69.42 & 0.9370 \\
Ours           & 91.63 & 0.9937 & 77.98 & 0.9759 & 90.35 & 0.9899 & 90.71 & 0.9712 & 54.00 & 0.6985 & 66.37 & 0.9222 \\
\bottomrule 
\end{tabular}
\end{adjustbox}
\end{table*}

Across all of the evaluated MedMNIST tasks, the proposed model achieves competitive performance, while maintaining a substantially lower computational footprint, compared to larger pretrained baselines. The model achieves an AUC exceeding 0.97 on seven of the 11 datasets, and on six of them it is within one point of the best reference model. On OCTMNIST, it achieves 86.60\% accuracy and 0.9865 AUC, outperforming six of the ten reference models, including CLIP, EVA-02 and DINO ViT-B/16, and behind VGG16, DenseNet-121, SAM and ViT-B/16. On PneumoniaMNIST, it obtains an accuracy of 90.71\% comparable to the best baseline, and an AUC of 0.9712 outperforming five reference models. On BreastMNIST, the model achieves an AUC of 0.8490 outperforming all the transformer-based models. On BloodMNIST, OrganAMNIST and OrganCMNIST, the accuracy is within $1.3-2.8$ percentage points(pp) of the best-performing model, while the AUC is within $0.0005-0.0038$. On OrganSMNIST and PathMNIST, it maintains competitive AUC scores within $0.0071-0.0091$ of the best performing models. 
However, the model exhibits comparatively lower performance on the more challenging datasets, which are characterized by substantial class imbalance, limited inter-class separability, and very subtle, fine-grained discriminative features. On TissueMNIST, it achieves an accuracy of 66.37\% and an AUC of 0.9222, but remains comparable with several larger baselines. The weakest performance is observed on DermaMNIST and RetinaMNIST, both of which typically also rely on color-dependent discriminative cues, suggesting a limitation of the model operating only on grayscale inputs. Overall, the proposed model demonstrates competitive classification performance across the evaluated datasets, despite variations in dataset complexity and characteristics. 

\begin{figure*}[h]
	\centering 
	\includegraphics[width=\textwidth]{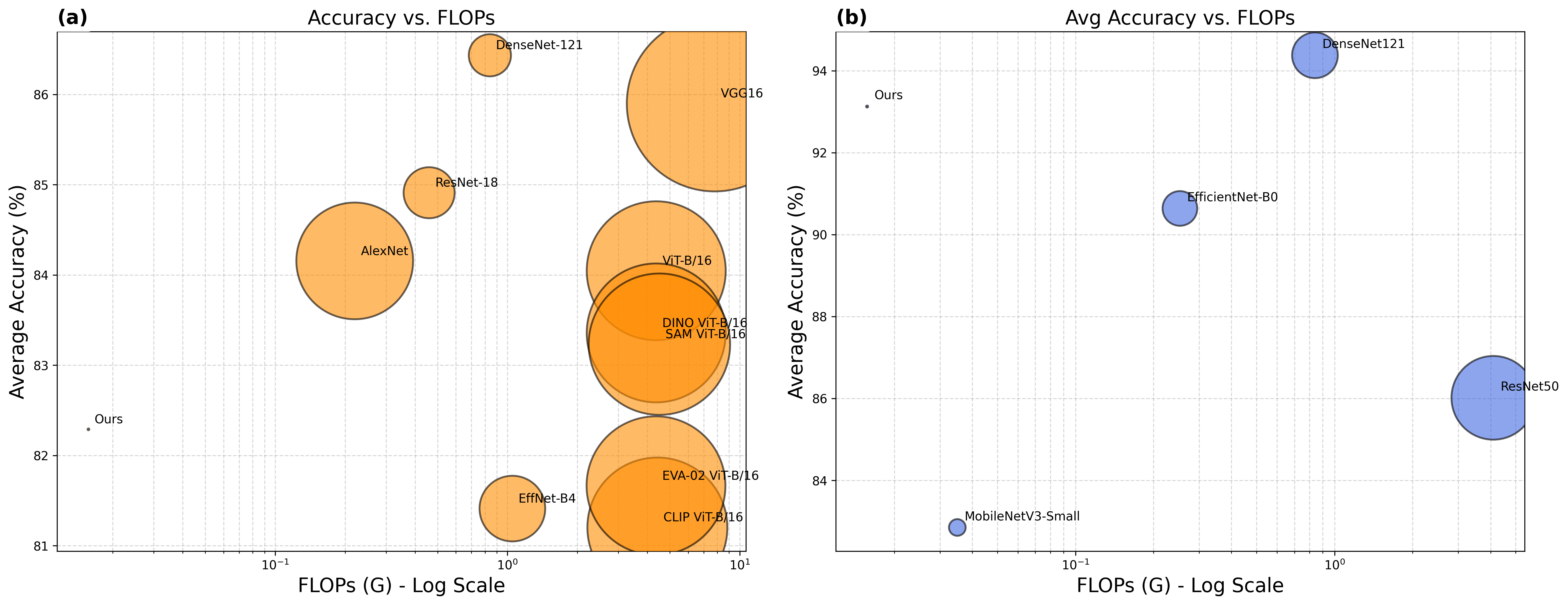}	
	\caption{Average accuracy vs. total FLOPs (log scale) across (a) MedMNIST (b) Non-MedMNIST. Bubble sizes denote number of parameters.}
    \label{acc_flops}
\end{figure*}

Importantly, these results are achieved with only approximately 0.0137–0.0151 million parameters and 0.0158 GFLOPs per $128 \times 128$ input, and less than 60 KB of weights (under 230 KB for the full model). This represents reductions of more than 99\% in both parameter count and computational complexity compared to most of the competing baselines, demonstrating a substantial advantage in efficiency. For instance, it is more than $500 \times$ smaller than DenseNet-121. To visually demonstrate this, we plot average accuracy against total FLOPS across the MedMNIST datasets in Fig. \ref{acc_flops}a. The proposed model lies substantially farther to the left than all reference models, while achieving a mean accuracy of 82.3\%, outperforming three considerably larger models: EfficientNet-B4, CLIP ViT-B/16, and EVA-02 ViT-B/16. The other models with higher mean accuracy are $0.9-4.1$ pp better, at 500 to 10,000 times the parameters. Overall, the results demonstrate the potential of the proposed method for achieving competitive medical image classification performance with a substantially smaller computational cost and model size. 

\subsubsection{Performance on Non-MedMNIST Medical Image Datasets}
We further evaluate the proposed model on nine additional datasets, comparing it against established baselines like DenseNet-121 and ResNet-50, as well as lightweight baselines like EfficientNet-B0 and MobileNetV3-Small. All models were trained from scratch under the same experimental setup to ensure a fair comparison. The results are reported in Table~\ref{tab:performance_comparison}. 

\begin{table*}[h]
\centering
\caption{Performance comparison of our proposed method against baseline models across multiple benchmark datasets. (\textbf{Bold} represents best values, and \underline{underline} represents second-best values.)}
\label{tab:performance_comparison}
\begin{adjustbox}{width=\textwidth}
\begin{tabular}{llcccccccc}
\toprule
\textbf{Dataset} & \textbf{Model} & \textbf{Params (M)} & \textbf{FLOPs (G)} & \textbf{Accuracy} & \textbf{Precision} & \textbf{Sensitivity} & \textbf{Specificity} & \textbf{F1-Score} & \textbf{AUC} \\
\midrule
\multirow{5}{*}{BRISC} 
 & Ours          & \textbf{0.0139} & \textbf{0.0158} & \underline{0.9500} & \underline{0.9525} & \underline{0.9540} & 0.9827 & \underline{0.9530} & \underline{0.9956} \\
 & DenseNet-121  & 7.0353 & 1.7997 & \textbf{0.9750} & \textbf{0.9731} & \textbf{0.9781} & \textbf{0.9916} & \textbf{0.9754} & \textbf{0.9989} \\
 & EfficientNet-B0 & 4.0541 & 0.2530 & \underline{0.9500} & 0.9464 & \underline{0.9540} & \underline{0.9831} & 0.9498 & 0.9934 \\
 & ResNet-50     & 23.5896 & 2.4727 & 0.8620 & 0.8556 & 0.8781 & 0.9561 & 0.8542 & 0.9782 \\
 & MobileNetV3-S & 0.9411 & 0.0352 & 0.9090 & 0.8989 & 0.9196 & 0.9701 & 0.9062 & 0.9829 \\
\midrule
\multirow{5}{*}{COVID-19} 
 & Ours          & \textbf{0.0139} & \textbf{0.0158} & \underline{0.9096} & \underline{0.9310} & 0.9079 & {0.9612} & \underline{0.9185} & \underline{0.9850} \\
 & DenseNet-121  & 7.0353 & 1.7997 & \textbf{0.9228} & \textbf{0.9390} & \textbf{0.9327} & \textbf{0.9684} & \textbf{0.9358} & \textbf{0.9869} \\
 & EfficientNet-B0 & 4.0541 & 0.2530 & 0.9009 & 0.9256 & 0.8990 & 0.9574 & 0.9113 & 0.9768 \\
 & ResNet-50     & 23.5896 & 2.4727 & 0.9006 & 0.9101 & \underline{0.9127} & \underline{0.9618} & 0.9111 & 0.9828 \\
 & MobileNetV3-S & 0.9411 & 0.0352 & 0.9039 & 0.9202 & 0.9090 & 0.9610 & 0.9144 & 0.9767 \\
\midrule
\multirow{5}{*}{Mendeley LBC Cervical Cancer} 
 & Ours          & \textbf{0.0139} & \textbf{0.0158} & \underline{0.9219} & \underline{0.8833} & \underline{0.8453} & \underline{0.9576} & \underline{0.8521} & \underline{0.9840} \\
 & DenseNet-121  & 7.0353 & 1.7997 & \textbf{0.9531} & \textbf{0.8937} & \textbf{0.9093} & \textbf{0.9826} & \textbf{0.8929} & \textbf{0.9943} \\
 & EfficientNet-B0 & 4.0541 & 0.2530 & 0.8750 & 0.7319 & 0.7075 & 0.9534 & 0.7170 & 0.9633 \\
 & ResNet-50     & 23.5896 & 2.4727 & 0.6510 & 0.2794 & 0.2976 & 0.7602 & 0.2736 & 0.5133 \\
 & MobileNetV3-S & 0.9411 & 0.0352 & 0.6562 & 0.1641 & 0.2500 & 0.7500 & 0.1981 & 0.5177 \\
\midrule
\multirow{5}{*}{Fetal Planes DB} 
 & Ours          & \textbf{0.0142} & \textbf{0.0158} & \underline{0.8824} & {0.8497} & \underline{0.8913} & \underline{0.9771} & \underline{0.8638} & \underline{0.9864} \\
 & DenseNet-121  & 7.0374 & 1.7997 & \textbf{0.9167} & \textbf{0.8982} & \textbf{0.9224} & \textbf{0.9828} & \textbf{0.9090} & \textbf{0.9903} \\
 & EfficientNet-B0 & 4.0567 & 0.2530 & 0.8609 & 0.8283 & 0.8486 & 0.9717 & 0.8365 & 0.9760 \\
 & ResNet-50     & 23.5937 & 2.4727 & 0.8782 & \underline{0.8548} & 0.8737 & 0.9749 & 0.8607 & 0.9829 \\
 & MobileNetV3-S & 0.9423 & 0.0352 & 0.8473 & 0.8247 & 0.8139 & 0.9681 & 0.8132 & 0.9765 \\
\midrule
\multirow{5}{*}{KU-Optofil-PBC} 
 & Ours          & \textbf{0.0151} & \textbf{0.0158} & \underline{0.9350} & \textbf{0.8353} & \underline{0.7132} & \underline{0.9937} & \underline{0.7201} & \textbf{0.9899} \\
 & DenseNet-121  & 7.0446 & 1.7997 & \textbf{0.9390} & \underline{0.7931} & \textbf{0.7320} & \textbf{0.9942} & \textbf{0.7472} & \underline{0.9861} \\
 & EfficientNet-B0 & 4.0656 & 0.2531 & 0.9244 & 0.7248 & 0.6755 & 0.9926 & 0.6894 & 0.9664 \\
 & ResNet-50     & 23.6081 & 2.4727 & 0.9081 & 0.6621 & 0.6784 & 0.9915 & 0.6586 & 0.9733 \\
 & MobileNetV3-S & 0.9463 & 0.0352 & 0.9179 & 0.7215 & {0.6825} & 0.9924 & {0.6903} & 0.9698 \\
\midrule
\multirow{5}{*}{Kather-5K} 
 & Ours          & \textbf{0.0144} & \textbf{0.0158} & \underline{0.9010} & \textbf{0.9032} & \underline{0.8988} & \underline{0.9859} & \underline{0.8995} & \textbf{0.9920} \\
 & DenseNet-121  & 7.0394 & 1.7997 & \textbf{0.9029} & \underline{0.9009} & \textbf{0.8998} & \textbf{0.9862} & \textbf{0.9002} & \underline{0.9902} \\
 & EfficientNet-B0 & 4.0592 & 0.2530 & 0.8029 & 0.8002 & 0.7991 & 0.9719 & 0.7986 & 0.9718 \\
 & ResNet-50     & 23.5978 & 2.4727 & 0.7686 & 0.7758 & 0.7609 & 0.9670 & 0.7508 & 0.9688 \\
 & MobileNetV3-S & 0.9434 & 0.0352 & 0.7794 & 0.7721 & 0.7739 & 0.9685 & 0.7711 & 0.9621 \\
\midrule
\multirow{5}{*}{LAG} 
 & Ours          & \textbf{0.0137} & \textbf{0.0158} & 0.9293 & 0.8884 & \underline{0.9345} & \underline{0.9345} & 0.9078 & 0.9788 \\
 & DenseNet-121  & 7.0333 & 1.7997 & \textbf{0.9333} & \textbf{0.8997} & 0.9224 & 0.9224 & \underline{0.9103} & 0.9766 \\
 & EfficientNet-B0 & 4.0516 & 0.2530 & \underline{0.9323} & 0.8919 & \textbf{0.9395} & \textbf{0.9395} & \textbf{0.9119} & \textbf{0.9838} \\
 & ResNet-50     & 23.5855 & 2.4727 & 0.9091 & 0.8734 & 0.8756 & 0.8756 & 0.8745 & 0.9558 \\
 & MobileNetV3-S & 0.9400 & 0.0352 & 0.9263 & \underline{0.8966} & 0.9001 & 0.9001 & 0.8983 & \underline{0.9798} \\
\midrule
\multirow{5}{*}{PALM} 
 & Ours          & \textbf{0.0137} & \textbf{0.0158} & \textbf{0.9600} & \textbf{0.9596} & \textbf{0.9602} & \textbf{0.9602} & \textbf{0.9599} & \textbf{0.9914} \\
 & DenseNet-121  & 7.0333 & 1.7997 & \underline{0.9575} & \underline{0.9570} & \underline{0.9578} & \underline{0.9578} & \underline{0.9574} & \underline{0.9878} \\
 & EfficientNet-B0 & 4.0516 & 0.2530 & 0.9175 & 0.9189 & 0.9203 & 0.9203 & 0.9175 & 0.9752 \\
 & ResNet-50     & 23.5855 & 2.4727 & 0.8875 & 0.8899 & 0.8849 & 0.8849 & 0.8864 & 0.9577 \\
 & MobileNetV3-S & 0.9400 & 0.0352 & 0.5850 & 0.7413 & 0.5568 & 0.5568 & 0.4673 & 0.8145 \\
\midrule
\multirow{5}{*}{TB Chest} 
 & Ours          & \textbf{0.0137} & \textbf{0.0158} & \underline{0.9921} & 0.9921 & 0.9921 & 0.9921 & \underline{0.9921} & 0.9981 \\
 & DenseNet-121  & 7.0333 & 1.7997 & \textbf{0.9936} & \textbf{0.9936} & \underline{0.9935} & \underline{0.9935} & \textbf{0.9936} & \underline{0.9988} \\
 & EfficientNet-B0 & 4.0516 & 0.2530 & \textbf{0.9936} & \underline{0.9935} & \textbf{0.9936} & \textbf{0.9936} & \textbf{0.9936} & \textbf{0.9992} \\
 & ResNet-50     & 23.5855 & 2.4727 & 0.9764 & 0.9763 & 0.9764 & 0.9764 & 0.9764 & 0.9966 \\
 & MobileNetV3-S & 0.9400 & 0.0352 & 0.9842 & 0.9843 & 0.9842 & 0.9842 & 0.9842 & 0.9977 \\
\bottomrule
\end{tabular}
\end{adjustbox}
\end{table*}

Despite its small size, the proposed model achieves competitive performance across all nine datasets and across all evaluation metrics. It ranks among the top two in accuracy, sensitivity, AUC and F1-score on seven datasets each, and in precision across six datasets. The model maintains an accuracy above 88\% and an AUC above 0.978 across all nine datasets. Averaged over the datasets, it achieves an accuracy of 93.13\%, an F1-score of 0.8963, and an AUC of 0.9890, outperforming EfficientNet-B0, ResNet-50, and MobileNetV3-Small by 2.49, 7.11, and 9.69 pp in mean accuracy, and 3.79, 11.34, and 15.81 pp in mean F1-score, respectively. We note that two of the baselines overfit on the smallest datasets: ResNet-50 and MobileNetV3-Small on Mendeley LBC, and MobileNetV3-Small on PALM, which also affects the mean gaps. Excluding these, the mean accuracy margin of the proposed model is 4.6 pp over ResNet-50 (excluding Mendeley LBC) and 3.3 pp over MobileNetV3-Small (excluding Mendeley LBC and PALM). It also remains within 1.25 pp in mean accuracy and 1.72 pp in mean F1-score of DenseNet-121. On PALM, the proposed model exceeds DenseNet-121 on all metrics and on KU-Optofil-PBC it exceeds it in precision and AUC and is within 0.4~pp in accuracy.

Notably, these results are again achieved with only $0.0137-0.0151$~M parameters and ~0.0158~GFLOPs per input, corresponding to approximately $467-514\times$ fewer parameters and $114\times$ fewer FLOPs than DenseNet-121, $270-296\times$ and $16\times$ fewer than EfficientNet-B0, and $1,564-1,724\times$ and $157\times$ fewer than ResNet-50. Even relative to MobileNetV3-Small, the smallest baseline, the proposed model requires $63-69\times$ fewer parameters and $2.2\times$ fewer FLOPs while achieving higher accuracy and F1-score on every dataset. As shown in Fig.~\ref{acc_flops}b, the proposed model occupies the lowest-cost region of the plot while remaining close to the accuracy of DenseNet-121. These findings further indicate that the proposed model generalizes across medical imaging modalities, dataset scales, and tasks, at a fraction of the computational cost of standard architectures.

\subsection{Ablation Study}

We ablate the components of the proposed model on three datasets from distinct medical imaging modalities: Kather-5K, Fetal Planes, and PneumoniaMNIST. All experiments were performed under the same experimental setup. The results are summarized in Table \ref{tab:ablation}. 

\begin{table*}[h]
\centering
\caption{Ablation experiments evaluating the different components across various datasets. $\phi$ and $\theta$ represent the histogram spectra, ConvBody represents the separable convolutional body, Proto represents the prototype classifier head and Params represents parameter size.}
\label{tab:ablation}
\small
\setlength{\tabcolsep}{4.5pt}
\begin{tabular}{l ccccc cc cc}
\toprule
\textbf{Dataset} & \textbf{PolarHist} & \textbf{\hspace{0.45cm}$\phi$\hspace{0.45cm}} & \textbf{\hspace{0.45cm}$\theta$\hspace{0.45cm}} & \textbf{ConvBody} & \textbf{Proto} & \textbf{Acc (\%)} & \textbf{AUC} & \textbf{Params (K)} & \textbf{FLOPs (M)} \\
\midrule
\multirow{6}{*}{\textbf{Kather-5K}} 
 & $\checkmark$ & $\checkmark$ & $\checkmark$ & $\checkmark$ & $\checkmark$ & {90.10} & {0.9920} & 14.45 & 15.75 \\
 & $\times$     & $\times$     & $\times$     & $\checkmark$ & $\checkmark$ & 87.16 & 0.9867 & 14.67 & 13.16  \\
 & $\checkmark$ & $\times$     & $\checkmark$ & $\checkmark$ & $\checkmark$ & 88.92 & 0.9879 & 13.42 & 13.65 \\
 & $\checkmark$ & $\checkmark$ & $\times$     & $\checkmark$ & $\checkmark$ & 88.82 & 0.9888 & 13.42 & 13.65 \\
 & $\checkmark$ & $\checkmark$ & $\checkmark$ & $\times$     & $\checkmark$ & 88.43 & 0.9889 & 2.38  & 7.16  \\
 & $\checkmark$ & $\checkmark$ & $\checkmark$ & $\checkmark$ & $\times$     & 89.61 & 0.9903 & 14.45 & 15.75 \\
\midrule
\multirow{6}{*}{\textbf{Fetal Planes}} 
 & $\checkmark$ & $\checkmark$ & $\checkmark$ & $\checkmark$ & $\checkmark$ & {88.24} & {0.9864} & 14.19 & 15.75 \\
 & $\times$     & $\times$     & $\times$     & $\checkmark$ & $\checkmark$ & 85.56 & 0.9777 & 14.42 & 13.16  \\
 & $\checkmark$ & $\times$     & $\checkmark$ & $\checkmark$ & $\checkmark$ & 84.73 & 0.9776 & 13.17 & 13.65 \\
 & $\checkmark$ & $\checkmark$ & $\times$     & $\checkmark$ & $\checkmark$ & 85.66 & 0.9817 & 13.17 & 13.65 \\
 & $\checkmark$ & $\checkmark$ & $\checkmark$ & $\times$     & $\checkmark$ & 81.09 & 0.9649 & 2.32  & 7.16  \\
 & $\checkmark$ & $\checkmark$ & $\checkmark$ & $\checkmark$ & $\times$     & 86.91 & 0.9812 & 14.20 & 15.75 \\
\midrule
\multirow{6}{*}{\textbf{Pneumonia}} 
 & $\checkmark$ & $\checkmark$ & $\checkmark$ & $\checkmark$ & $\checkmark$ & {90.71} & {0.9712} & 13.68 & 15.75 \\
 & $\times$     & $\times$     & $\times$     & $\checkmark$ & $\checkmark$ & 85.10 & 0.9644 & 13.91 & 13.16  \\
 & $\checkmark$ & $\times$     & $\checkmark$ & $\checkmark$ & $\checkmark$ & 85.42 & 0.9450 & 12.65 & 13.65 \\
 & $\checkmark$ & $\checkmark$ & $\times$     & $\checkmark$ & $\checkmark$ & 87.98 & 0.9708 & 12.65 & 13.65 \\
 & $\checkmark$ & $\checkmark$ & $\checkmark$ & $\times$     & $\checkmark$ & 89.10 & 0.9709 & 2.19  & 7.16  \\
 & $\checkmark$ & $\checkmark$ & $\checkmark$ & $\checkmark$ & $\times$     & 87.82 & 0.9697 & 13.68 & 15.74 \\
\bottomrule
\end{tabular}
\end{table*}

We first investigate the contribution of the PolarHist module by replacing it with a standard convolutional layer with similar configuration ($4\times4$ convolution of stride 4 with 16 filters and ReLU activation). This leads to accuracy reductions of 2.94, 2.68, and 5.61 pp across the three benchmarks, indicating that the filters together with the angular and energy encoding provide a more effective first representation. We also examine the individual contributions of its $\phi$ and $\theta$ spectra. Removing the $\phi$ spectrum reduces accuracy by 1.18, 3.51, and 5.29 pp, while removing the $\theta$ spectrum results in reductions of 1.28, 2.58, and 2.73 pp respectively. This suggests that both spectral representations provide complementary information.
Ablating the separable convolutional body further reduces the model complexity, decreasing the parameter count from approximately 14K to 2.4K and FLOPs from 15.75M to 7.16M. This model still achieves 88.4\%, 81.1\% and 89.1\%, corresponding to reductions of 1.7, 7.2 and 1.6 pp. This shows that PolarHist can support a much smaller model with a modest accuracy cost on some tasks, while learned features are needed for others. This also suggests potential for developing even lighter task-specific variants.
Finally, replacing the prototype head (along with its L2 normalization) with a conventional dense layer reduces accuracy by 0.5, 1.3, and 2.9 pp, despite similar computational cost. This indicates that the prototype-based parameterization offers a slightly more effective classification mechanism than an unconstrained dense layer. Moreover, representing each class through a learnable prototype offers comparatively better interpretability. 

\subsection{Qualitative Analysis}
To examine the interpretability of the proposed model, we inspect the intermediate feature maps and the learned embedding space. Since the logits are negative squared distances to class prototypes, a prediction can be related to the training exemplars that lie closest to the predicted prototype in the embedding space. We first visualize the 16 PolarHist channels to examine how the network encodes the dual spectrum maps. We then retrieve the training exemplars nearest to each prototype to visually interpret them. Finally, we retrieve the nearest training neighbors of held-out test queries to interpret the learned embedding space. Examples shown were selected from randomly drawn samples. To quantitatively back these observations, Table~\ref{tab:purity} reports prototype purity@$k$ for $k$ = 5 and 10 across all datasets. On the training set, the neighborhoods are pure on most datasets with mean purity@5 of 0.978, and 1.000 on 16 of 20, indicating that each prototype lies within the region of its own class as expected. This also carries on to the test set, where mean purity is 0.927 at $k=5$ and 0.929 at $k=10$, and it is at least 0.90 on 16 of the 20 datasets. The lowest values occur on DermaMNIST and RetinaMNIST which is also where model performance is lowest.

\begin{table*}[h]
\centering
\caption{Prototype purity@$k$ for $k=5$ and $k=10$ on the training and test sets.}
\label{tab:purity}
\scriptsize
\setlength{\tabcolsep}{3pt}
\begin{tabular}{l cc cc @{\hspace{1.2em}} l cc cc @{\hspace{1.2em}} l cc cc}
\toprule
\multirow{2}{*}{\textbf{Dataset}} & \multicolumn{2}{c}{\textbf{$k=5$}} & \multicolumn{2}{c}{\textbf{$k=10$}} &
\multirow{2}{*}{\textbf{Dataset}} & \multicolumn{2}{c}{\textbf{$k=5$}} & \multicolumn{2}{c}{\textbf{$k=10$}} &
\multirow{2}{*}{\textbf{Dataset}} & \multicolumn{2}{c}{\textbf{$k=5$}} & \multicolumn{2}{c}{\textbf{$k=10$}} \\
\cmidrule(lr){2-3} \cmidrule(lr){4-5} \cmidrule(lr){7-8} \cmidrule(lr){9-10} \cmidrule(lr){12-13} \cmidrule(lr){14-15}
 & Train & Test & Train & Test & & Train & Test & Train & Test & & Train & Test & Train & Test \\
\midrule
BloodMNIST     & 1.000 & 1.000 & 1.000 & 1.000 & PathMNIST      & 1.000 & 0.978 & 1.000 & 0.956 & Fetal Planes DB & 1.000 & 0.967 & 1.000 & 0.983 \\
BreastMNIST    & 1.000 & 1.000 & 1.000 & 0.950 & PneumoniaMNIST & 1.000 & 1.000 & 1.000 & 1.000 & KU-Optofil-PBC  & 1.000 & 0.892 & 0.977 & 0.823 \\
DermaMNIST     & 0.886 & 0.686 & 0.886 & 0.686 & RetinaMNIST    & 0.800 & 0.480 & 0.740 & 0.500 & Kather-5K        & 1.000 & 1.000 & 1.000 & 1.000 \\
OCTMNIST       & 1.000 & 0.950 & 1.000 & 0.975 & TissueMNIST    & 0.900 & 0.900 & 0.900 & 0.938 & LAG             & 1.000 & 0.900 & 1.000 & 0.950 \\
OrganAMNIST    & 1.000 & 1.000 & 1.000 & 1.000 & BRISC          & 1.000 & 1.000 & 1.000 & 1.000 & PALM            & 1.000 & 1.000 & 1.000 & 1.000 \\
OrganCMNIST    & 1.000 & 1.000 & 1.000 & 1.000 & COVID-19       & 1.000 & 1.000 & 1.000 & 1.000 & TB Chest        & 1.000 & 1.000 & 1.000 & 1.000 \\
OrganSMNIST    & 0.964 & 0.891 & 0.945 & 0.927 & Mendeley LBC & 1.000 & 0.900 & 1.000 & 0.900 & \textbf{Mean}   & \textbf{0.978} & \textbf{0.927} & \textbf{0.972} & \textbf{0.929} \\
\bottomrule
\end{tabular}
\end{table*}

\begin{figure}[h]
\centering
\includegraphics[width=\columnwidth]{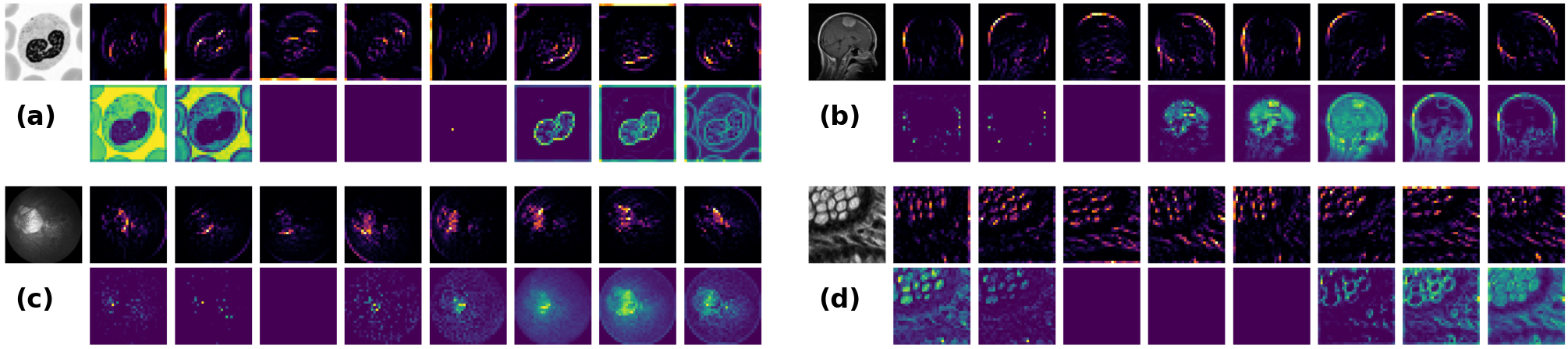}
\caption{PolarHist feature maps for representative samples from (a)~BloodMNIST, (b)~BRISC, (c)~PALM and (d)~Kather-5K. For each input, the top row shows the $\theta$ channels $\theta_0-\theta_7$ and the bottom row the $\phi$ channels $\phi_0-\phi_7$.}
\label{fig:bins}
\end{figure}

Fig.~\ref{fig:bins} shows the 16-channel dual-spectrum output for samples from four imaging modalities. The $\theta$ channels respond selectively to boundaries whose direction, as given by the angle $\theta$, lies near the corresponding bin center, so that different channels highlight different angular segments of the same contour. The $\phi$ channels partition the image into regions of different local structure. In the BloodMNIST sample, for instance, some channels respond to the background while others respond to the nucleus and the cell boundary. We also observe that a few $\phi$ channels remain inactive for some inputs and not all $\phi$ bins are used for every modality. Overall, the two spectra decompose each image into complementary angular and energy-weighted descriptions before any learned convolutional body.

\begin{figure*}[h]
\centering
\includegraphics[width=\textwidth]{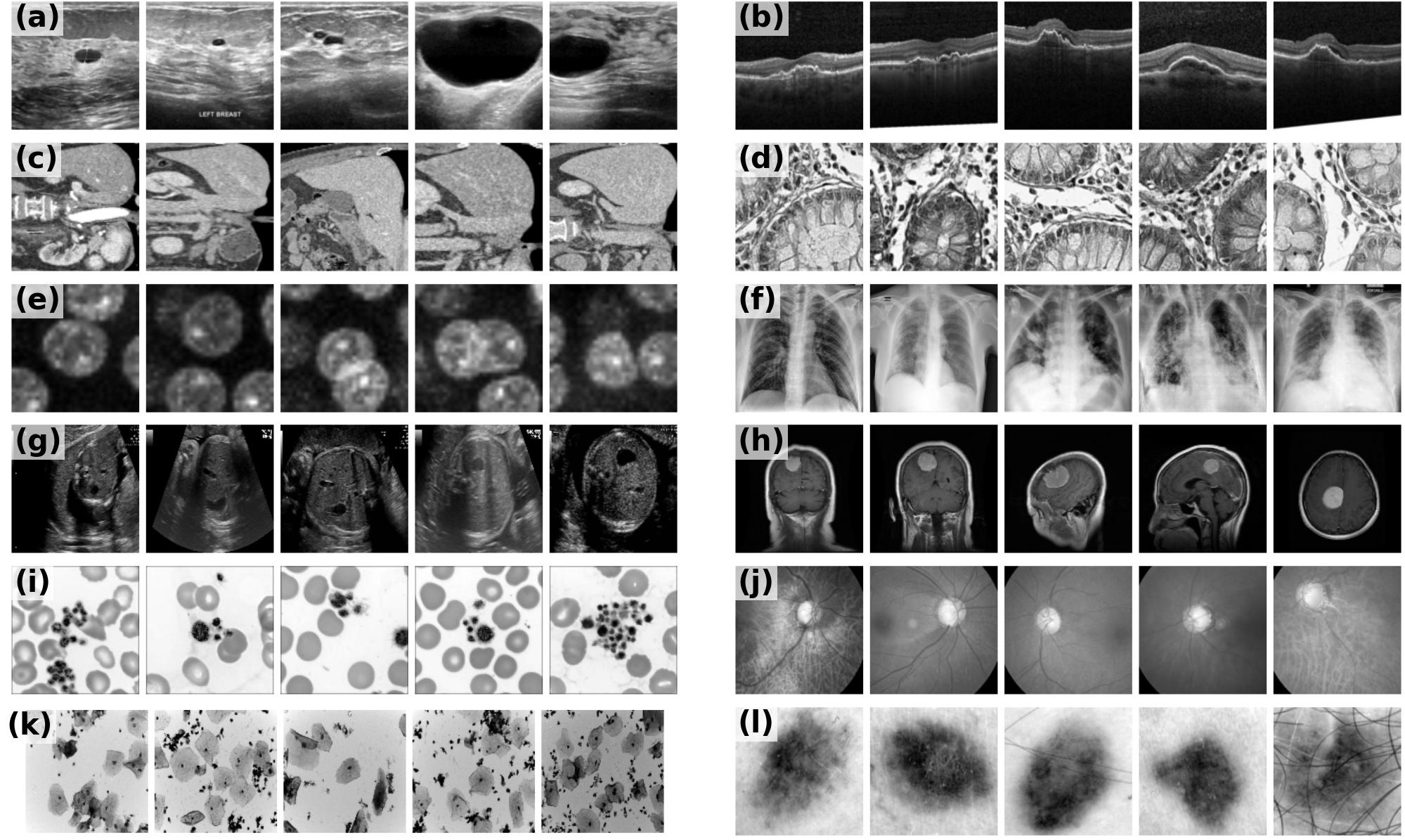}
\caption{Nearest five training samples of a learned class prototype, ordered by increasing distance, across:
(a) BreastMNIST (malignant) (b) OCTMNIST (CNV) (c) OrganCMNIST (liver) (d) PathMNIST (normal colon mucosa) (e) TissueMNIST (distal convoluted tubule) (f) COVID-19 Radiography Dataset (COVID) (g) Fetal Planes DB (fetal abdomen) (h) BRISC (meningioma) (i) KU-Optofil-PBC (platelet cluster) (j) LAG (glaucoma) (k) Mendeley LBC (NILM) and (l) DermaMNIST (melanocytic nevi).
}
\label{fig:protos}
\end{figure*}

To examine what the prototypes represent, we retrieve each prototype's five nearest training samples in the latent space. As shown in Fig.~\ref{fig:protos}, the retrieved samples share class-defining characteristics like lesion appearance, tissue texture or cell morphology while differing in viewpoint, scale or acquisition conditions. For instance, the ultrasound samples in Fig.~\ref{fig:protos}a show similar lesion morphology despite differences in shape and size, the OCT samples in Fig.~\ref{fig:protos}b retain similar retinal layer structures, the histopathology samples in Fig.~\ref{fig:protos}d share recurring glandular and cellular patterns, the blood smear samples in Fig.~\ref{fig:protos}i exhibit similar clusters of platelets despite variations in cell arrangement and the MRI samples in Fig.~\ref{fig:protos}h show tumors with similar appearance across different imaging planes and orientations. These similarities suggest that the prototypes capture recurring class-specific patterns which correspond to recognizable training cases.

\begin{figure*}[h]
\centering
\includegraphics[width=\textwidth]{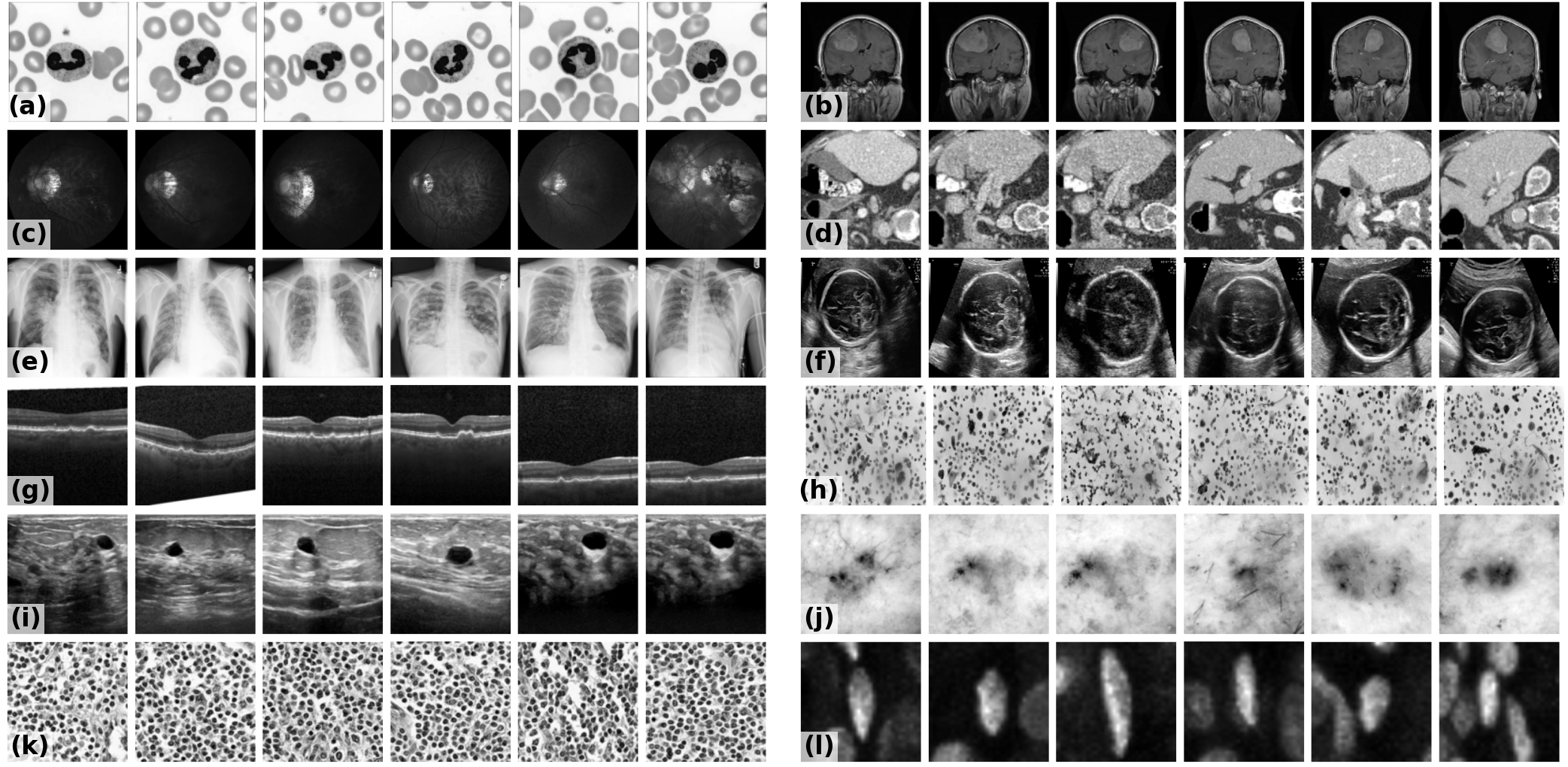}
\caption{Nearest training neighbors of held-out test queries. In each panel
(a)-(l), the leftmost image is the test query and the next five are its
nearest training images in the embedding space, ordered by increasing distance: 
(a) KU-Optofil-PBC (b) BRISC (c) PALM (d) OrganAMNIST (e) COVID-19 Radiography Dataset (f) Fetal Planes DB (g) OCTMNIST (h) Mendeley LBC Cervical Cancer (i) BreastMNIST (j) DermaMNIST (k) PathMNIST, and (l) TissueMNIST.}
\label{fig:queries}
\end{figure*}

We further retrieve the nearest training neighbors of held-out test samples to examine the quality of the feature space. While classification is governed by prototype distance, this retrieval shows whether unseen samples cluster near morphologically similar training cases. As shown in Fig.~\ref{fig:queries}, the retrieved neighbors share salient characteristics of the query image across modalities. For instance, blood smear images retain similar cell morphology and cellular distributions in Fig.~\ref{fig:queries}a, brain MRI samples show comparable tumor appearance and location in Fig.~\ref{fig:queries}b, and abdominal CT images exhibit similar anatomical structures in Fig.~\ref{fig:queries}d. Similar patterns are also evident in chest radiographs in Fig.~\ref{fig:queries}e, fetal ultrasound images in Fig.~\ref{fig:queries}f, and OCT scans in Fig.~\ref{fig:queries}g, where retrieved samples preserve characteristic tissue structures despite differences in image appearance. This indicates that the learned embedding is semantically organized, which could be useful for exemplar-based explanation of individual predictions. 

\paragraph{Failure cases}

\begin{figure}[h]
\centering
\includegraphics[width=\columnwidth]{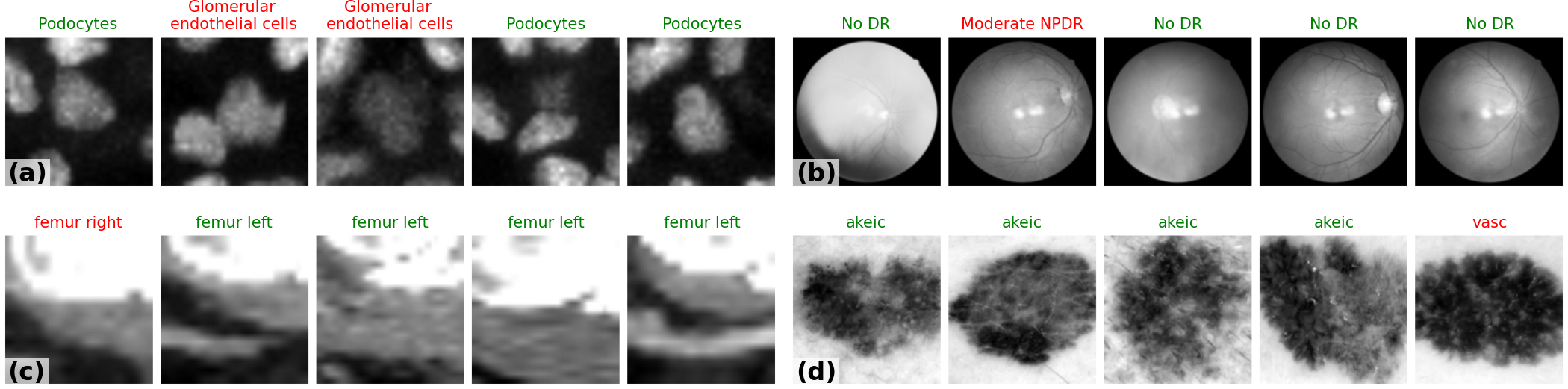}
\caption{Prototype-neighborhood impurity of prototypes across: (a) TissueMNIST (podocytes), (b) RetinaMNIST (No DR), (c) OrganSMNIST (femur left), and (d) DermaMNIST (melanoma). Red labels denote class mismatches.}
\label{fig:protofail}
\end{figure}

\begin{figure*}[h]
\centering
\includegraphics[width=\textwidth]{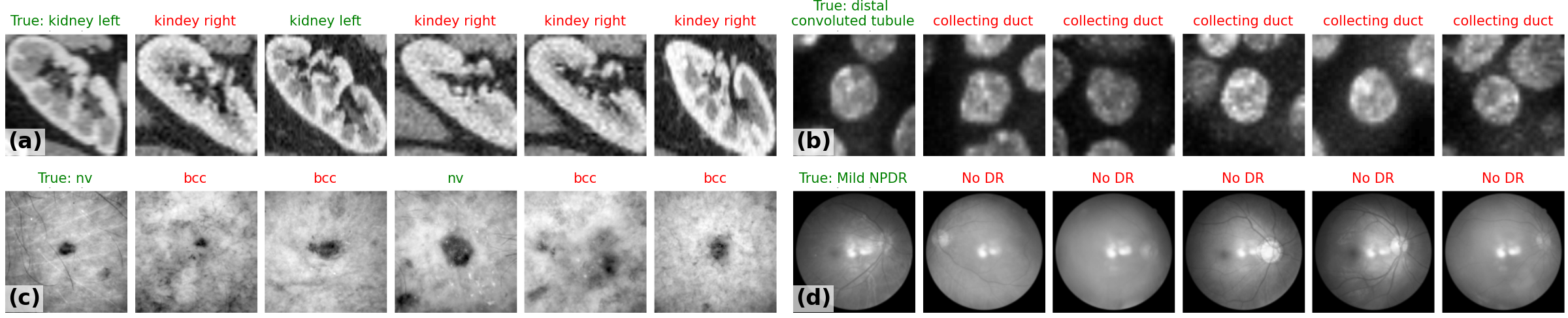}
\caption{Nearest-neighbor retrieval error cases for held-out test queries across: (a) OrganSMNIST, (b) TissueMNIST, (c) DermaMNIST, and (d) RetinaMNIST. Leftmost image represents the test query and red labels indicate mismatch with the true class.}
\label{fig:queryfail}
\end{figure*}

While the embeddings are mostly well-separated, the visual analysis also reveals occasional overlaps within both learned prototype neighborhoods (Fig.~\ref{fig:protofail}) and test case retrievals (Fig.~\ref{fig:queryfail}). Notably, these overlaps are observed to occur in the more challenging benchmarks, mainly between visually similar classes with low inter-class variance. These failure cases highlight some challenges and visual ambiguities associated with such datasets. First, operating on single-channel grayscale inputs discards color information. This can be observed in Fig.~\ref{fig:protofail}d where the melanoma prototype retrieves a melanocytic nevi sample or in Fig.~\ref{fig:queryfail}c where a melanocytic nevi query retrieves basal cell carcinoma neighbors. Second, very subtle and fine-grained features are more difficult to differentiate, as evidenced by cases in RetinaMNIST, where classes exhibit low inter-class variation. Lastly, near-identical structures and anatomical symmetries between different classes may produce similar representations. This can be observed in Fig.~\ref{fig:protofail}c, where a left femur prototype retrieves a right femur sample or in Fig.~\ref{fig:queryfail}a where a left kidney query maps to right kidney samples. Similarly in Fig.~\ref{fig:protofail}a the podocytes prototype retrieves glomerular endothelial cells samples and in Fig.~\ref{fig:queryfail}b a distal convoluted tubule query maps to collecting duct samples due to structural similarities.

\section{Discussion}
\label{sec5}

\subsection{Design implications}
Three principles follow from the experiments. First, the structure imposed by the front end appears to matter more than its parameter count. PolarHist contains only 45 parameters, yet replacing it with a learned convolution of the same output dimensions (and more parameters), reduces accuracy by 2.7-5.6 pp across the three ablation datasets. This suggests that the improvement comes from the specific structure of the PolarHist computation. It provides a decomposition into magnitudes and angles that a conventional learned layer would otherwise need to learn from data. This is then organized into cell histograms and soft angular binning and energy weighting is performed to produce a structured representation that can be processed by a relatively small convolutional body. PolarHist holds 0.3\% of the parameters and about 20\% of the FLOPs making an efficient front end for initial representations. 
Second, PolarHist and the learned separable convolutional body appear to serve complementary roles. Removing the separable convolutional body, leaving approximately 2.2–2.4K parameters and 7.2M FLOPs, retains 88.4\% accuracy on Kather-5K and 89.1\% on PneumoniaMNIST, but reduces performance by approximately 7 pp on Fetal Planes. This difference is consistent with the distinct nature of the classification tasks. Kather-5K and PneumoniaMNIST are mostly separable through local texture statistics while Fetal Planes would require the recognition of spatial relationships between anatomical structures across the image, for which the receptive field and hierarchical feature aggregation of the learned body become beneficial. PolarHist therefore provides a representation of local structural information, while the convolutional body learns how these features combine to support more complex spatial discrimination. This suggests scope for developing even lighter task-specific models.
Third, the two angular spectra appear to carry complementary information. On the three ablation datasets, removing the $\theta$ spectrum reduced accuracy by $1.3-2.7$ points and removing the $\phi$ spectrum by $1.2-5.3$ points. The relative importance of each varied between datasets, suggesting that neither alone captures all the local structure the classifier uses. 

\subsection{Positioning}
PolarHist differs from prior work along some design choices. Unlike descriptors that are fixed, whether computed outside the network or embedded in it, it is trained end-to-end with the classifier, and its first representation includes second-order responses. Unlike predefined filter banks, it places its structure in the nonlinear angle, energy and histogram computation applied to five small filters, and uses a single configuration for all datasets. It bins continuous angles weighted by response energy and adds a second-order spectrum. Finally, whereas efficient architectures or compact medical networks reduce the cost of learned feature extraction through design, PolarHist constrains the form of the first representation, and the two routes could be combined. Our prototype head supports inspection of similar training cases but, unlike part-prototype networks \cite{chen_this_2019}, does not localize the image regions behind a prediction. 
More broadly, large-scale architectures and pretrained reference models, such as those considered in MedMNIST+~\cite{doerrich_rethinking_2025}, pursue predictive performance through increased model capacity and pretraining. A structured front end offers a complementary route by constraining the form of the early representation rather than relying exclusively on learned features. With less than 60 KB of weights and 15.8 MFLOPs per image, the proposed model is a potential candidate for resource-constrained medical imaging applications. Its training from scratch also removes dependence on large pretrained backbones. 

\subsection{Prototype-based inspection}
The prototype head also provides an interpretability advantage beyond its role in classification. It slightly improved accuracy over a dense layer on all three ablation datasets at similar computational cost. It gives the classifier a simple geometry in which each class has a representative point and the logits are scaled distances to those points. The practical benefit is that the quantity that decides a prediction is also the quantity one can inspect. A prediction can be traced to the class prototype it lies closest to, and the training exemplars nearest to that prototype or to the query give a case-based account of why the model grouped the image with that class. The prototype purity results (Table~\ref{tab:purity}) also quantify how well this works. Neighborhoods are pure on most datasets, with a mean purity@5 of 0.978 on the training set and 0.927 on the test set. Purity is lowest on DermaMNIST and RetinaMNIST, which are also among the datasets with weaker classification performance, suggesting that the embedding space is less clearly organized by class when the available structural information is less discriminative. The retrieved neighbors also helped expose some of the model's failure modes, including confusion between left and right anatomical parts, and visually similar images.

\subsection{Limitations and future directions}
Several limitations of the current design and experimental evaluation remain. First, the grayscale input representation excludes color information, limiting PolarHist's ability to capture color-dependent features that can be important in modalities like dermoscopy and fundus imaging. Second, the front end is less suited to very subtle and fine-scale features that may not produce strong geometric responses. PolarHist summarizes structure in local $4\times4$ cells, and the body aggregates it with a small receptive field before global average pooling. This is well matched to texture and local morphology, but it gives the model limited access to the global arrangement of structures, and pooling could remove position information. This could also result in confusions between classes with near-identical structures. Third, a single prototype per class assumes that each class forms a relatively compact distribution in the embedding space, which may not hold for classes containing multiple distinct subtypes and higher intra-class variance. Finally, the evaluation is restricted to two-dimensional classification on public datasets without real world validation. Future work will focus on addressing these limitations by integrating color information, learnable bins, multiscale filters, and multi-prototype architectures. 

\section{Conclusion}
\label{sec6}
In this paper we investigated whether encoding local image structure into the front end through a nonlinear computation, instead of learning all of it from scratch, allows a medical image classifier to be made drastically smaller without losing its competitiveness. We proposed PolarHist, a differentiable front end that converts the responses of five trainable filters into magnitude and angle maps, and summarizes them as energy-weighted soft histograms over spatial cells. Combined with a separable-convolution body and a prototype classifier on normalized embeddings, it forms PolarHist-Net, a network of about 14K parameters and 0.0158 GFLOPs per 128×128 image. Across 20 datasets, the model remained competitive with much larger networks. It is strongest on texture and morphology-driven tasks. The ablations are consistent with the front-end structure contributing to this performance, and the prototype-based classification enables exemplar-based interpretation of the learned embedding space. This provides a promising direction for developing interpretable and computationally efficient medical image classifiers, particularly in resource-constrained settings. More generally, the results suggest that competitive medical image classification need not always require heavily parameterized backbones, and that a structured front end can reduce the representational burden on the learned layers.

\bibliographystyle{unsrt}  
\bibliography{references}

\end{document}